\documentclass[pdflatex,sn-mathphys-num]{sn-jnl}

\usepackage{graphicx}%
\usepackage{multirow}%
\usepackage{amsmath,amssymb,amsfonts}%
\usepackage{xcolor}%
\usepackage{textcomp}%
\usepackage{booktabs}%

\newcommand{\arcdeg}{\ensuremath{^\circ}}

\begin{document}

\title[Lead-glass MURA coded aperture: fabrication and imaging]{A lead-glass MURA coded aperture: fabrication quality evaluation and imaging performance analysis}

\author[1,2]{\fnm{Lu} \sur{Wang}}\email{wanglu21a@mails.ucas.ac.cn}
\author[1]{\fnm{Dali} \sur{Zhang}}\email{zhangdl@ihep.ac.cn}
\author*[1]{\fnm{Xinqiao} \sur{Li}}\email{lixq@ihep.ac.cn}
\author[3]{\fnm{Longhui} \sur{Li}}\email{bnullh@163.com}
\author[1]{\fnm{Sheng} \sur{Yang}}\email{yangsheng@ihep.ac.cn}
\author[1]{\fnm{Xiangyang} \sur{Wen}}\email{wenxy@ihep.ac.cn}
\author[1]{\fnm{Ke} \sur{Gong}}\email{gongk@ihep.ac.cn}
\author[1]{\fnm{Hailing} \sur{Qin}}\email{qinhl@ihep.ac.cn}
\author[1]{\fnm{Chenwei} \sur{Wang}}\email{cwwang@ihep.ac.cn}
\author[1]{\fnm{Zhenghua} \sur{An}}\email{anzh@ihep.ac.cn}
\author[4]{\fnm{Haopeng} \sur{Li}}\email{lihaopeng@ihep.ac.cn}
\author[1,5]{\fnm{Chao} \sur{Zheng}}\email{zhengchao97@ihep.ac.cn}
\author[1,2]{\fnm{Jiacong} \sur{Liu}}\email{liujiacong@ihep.ac.cn}
\author[3]{\fnm{Xiaoqing} \sur{Cong}}\email{cong\_stone@163.com}
\author[1]{\fnm{Shaolin} \sur{Xiong}}\email{xiongsl@ihep.ac.cn}
\author[1]{\fnm{Xiaojing} \sur{Liu}}\email{liuxj@ihep.ac.cn}
\author[1]{\fnm{Xiang} \sur{Ma}}\email{max@ihep.ac.cn}
\author[1]{\fnm{Xiaoyun} \sur{Zhao}}\email{xyzhao@ihep.ac.cn}
\author[1]{\fnm{Min} \sur{Gao}}\email{mgao@ihep.ac.cn}
\author[1]{\fnm{Jinzhou} \sur{Wang}}\email{jzwang@ihep.ac.cn}
\author[1]{\fnm{Zhiqiang} \sur{Ding}}\email{dingzq@ihep.ac.cn}
\author[6]{\fnm{Dejun} \sur{Gong}}\email{2206158255@qq.com}
\author[2]{\fnm{Jiaqi} \sur{Zheng}}\email{zhengjq@ihep.ac.cn}

\affil*[1]{\orgdiv{State Key Laboratory of Particle Astrophysics}, \orgname{Institute of High Energy Physics, Chinese Academy of Sciences}, \orgaddress{\city{Beijing}, \postcode{100049}, \country{China}}}

\affil[2]{\orgname{University of Chinese Academy of Sciences}, \orgaddress{\city{Beijing}, \postcode{100049}, \country{China}}}

\affil[3]{\orgname{North Night Vision Technology (Nanjing) Research Institute Co.}, \orgaddress{\city{Nanjing}, \postcode{210000}, \country{China}}}

\affil[4]{\orgdiv{School of Physics}, \orgname{Nankai University}, \orgaddress{\city{Tianjin}, \postcode{300350}, \country{China}}}

\affil[5]{\orgname{TIANFU Cosmic Ray Research Center}, \orgaddress{\city{Chengdu}, \postcode{610213}, \state{Sichuan}, \country{China}}}

\affil[6]{\orgdiv{School of Materials Science and Engineering}, \orgname{Nanchang University}, \orgaddress{\city{Nanchang}, \postcode{330031}, \country{China}}}

\abstract{Astronomical instruments are usually built to tight manufacturing tolerances, but it is rarely quantified how much real fabrication errors degrade the final image. For MURA coded apertures the problem is non-local: since the sky image is recovered by global cross-correlation decoding, a local pattern error spreads as systematic sidelobe noise over the whole field of view. We fabricated lightweight lead-glass microchannel MURA masks and evaluated their manufacturing precision with a microscopic morphological recognition pipeline that extracts four geometric error parameters: the tilt angle $\theta$, the area coefficient of variation $CV$, the circularity $C$ and the solidity $S$. Pearson correlation analysis reveals a clear fabrication--imaging hierarchy: global array tilt is the dominant driver of image degradation ($|r|=0.95$), followed by edge-shape regularity and area variation. Based on the measured mask map, we developed a calibration-informed regularised decoding algorithm that corrects for mask imperfections without a dedicated calibration exposure. Geant4 simulations of a Crab Nebula observation with the Soft X-ray Imager (SXI) show that the newly fabricated lead-glass aperture achieves accurate, high-quality imaging under realistic instrumental and space-background conditions. This work establishes a quantitative link between fabrication quality, imaging performance and decoding for lightweight lead-glass MURA masks.}


\maketitle

\section{Introduction}
\label{sec:intro}

Since the beginning of X-ray astronomy in the 1960s, space-borne instruments have relied on an
increasingly diverse set of imaging techniques. Grazing-incidence Wolter-I telescopes, from the
Einstein Observatory \cite{Giacconi1979} to the Chandra X-ray Observatory \cite{Weisskopf2000},
reach sub-arcsecond angular resolution in the soft X-ray band (0.1--10\,keV). Above
$\sim$10\,keV, the multilayer-coated optics of NuSTAR extend direct focusing to $\sim$80\,keV
\cite{Harrison2013}, while the collimated large-area detector arrays of Insight-HXMT cover the
band up to 250\,keV \cite{Zhang2020}. For wide-field monitoring at hard X-ray and soft gamma-ray
energies, coded aperture imaging gives much better angular resolution than a simple collimator
while keeping the payload compact and light \cite{Dicke1968,Ables1968,Skinner1995}. Examples
include INTEGRAL/IBIS (15\,keV--10\,MeV) \cite{Ubertini2003}, Swift/BAT (15--150\,keV)
\cite{Barthelmy2005}, and the ECLAIRs camera of the Sino-French SVOM mission (4--150\,keV)
\cite{Godet2014}. In the soft X-ray band, lobster-eye micropore optic (MPO) telescopes use
grazing-incidence reflection off the walls of square channels to monitor wide fields for
transients, as shown by the Wide-field X-ray Telescope on board Einstein Probe
\cite{Angel1979,Yuan2022EP,Cheng2025}.

Coded-aperture observatories have contributed to many areas of high-energy astrophysics.
INTEGRAL/IBIS produced a series of hard X-ray all-sky catalogues that greatly enlarged the
census of known sources \cite{Bird2016,Krivonos2022}. Among the new sources were two classes of
high-mass X-ray binary, the highly obscured systems and the supergiant fast X-ray transients
(SFXTs), whose numbers had been strongly underestimated before wide-field coded-mask monitoring
was available \cite{Negueruela2006}. INTEGRAL also settled the long-standing question
of the origin of the Galactic soft gamma-ray diffuse emission by attributing it to discrete
source populations \cite{Lebrun2004}, produced detailed maps of the 511\,keV
positron-annihilation line from the Galactic bulge and disc \cite{Bouchet2010,Siegert2016}, and
enabled spatially resolved spectroscopy of radioactive $^{26}$Al and the detection of $^{44}$Ti
from nucleosynthesis sites \cite{Kretschmer2013,Grebenev2012}. BeppoSAX (1996--2002) carried
two Wide Field Cameras (WFCs; 1.8--28\,keV, $\sim 40\arcdeg\times 40\arcdeg$) that provided the
first rapid X-ray localisation and afterglow detection of GRB\,970228, which confirmed the
cosmological origin of gamma-ray bursts and opened the era of multi-wavelength afterglow studies
\cite{Costa1997}. Over six years the WFCs accumulated $\sim$7\,Ms of exposure on the Galactic
bulge and recorded 1823 type-I X-ray bursts from nine prolific sources, which made it possible
to trace how the burst rate depends on the accretion rate and to identify quasi-periodic
recurrence and stable hydrogen burning at different accretion levels
\cite{Cornelisse2003,Verrecchia2007}. The Sino-French SVOM mission, launched in June 2024,
carries the ECLAIRs camera (4--150\,keV, $\sim$2\,sr field of view). Its 4\,keV low-energy
threshold, the lowest among current GRB monitors, was chosen to detect soft X-ray-rich and
high-redshift events. Early results include the localisation of GRB\,250314A at $z=7.3$
\cite{Cordier2025} and the detection of burst oscillations in the type-I X-ray burster
4U\,0614+091 \cite{LeStum2026}.

X-ray instrumentation is also changing in several respects at once (see the review by Goldwurm and
Gros \cite{GoldwurmGros2023}). Grazing-incidence optics are being developed towards larger effective
area and higher energies. Coded-aperture wide-field monitors are becoming smaller thanks to CMOS
detectors, microfabrication and lightweight mask materials \cite{Tamba2024}, and lobster-eye MPO
telescopes are extending wide-field coverage to the soft X-ray band \cite{Amati2021}. For all
of these designs payload mass and cost are decreasing, so that science instruments can now be
flown on CubeSats and other small satellites; the BlackCAT 6U CubeSat, a soft X-ray coded
aperture telescope, is a recent example \cite{Falcone2024,Colosimo2023}. Small payloads can be
placed in a range of orbits, from low-Earth orbit (LEO) to distant retrograde orbit (DRO), at
moderate launch cost, and they open up new observing programmes such as monitoring the X-ray
fluorescence of the lunar regolith excited during solar energetic-particle events. Wide-field
gamma-ray monitor constellations can survey most of the sky but give transient positions only
at the degree level \cite{Wen2019}. A compact coded-mask instrument working in the soft X-ray
band can refine these coarse triggers to arcminute-scale positions and can also monitor the
source population of the Galactic Centre over long periods. With these requirements in mind,
the Soft X-ray Imager (SXI) uses a lead-glass MURA coded aperture as its main imaging element
for small-satellite deployment \cite{Zhang2026SXI}.

In coded aperture imaging, the angular flux distribution of the sky is encoded by a patterned
opaque mask that casts a modulated shadow on a position-sensitive detector, and the sky image is
recovered by cyclic cross-correlation of the detector image with a matched decoding matrix
\cite{Skinner1995}. Fenimore and Cannon \cite{Fenimore1978} introduced the Uniformly Redundant
Array (URA), which gives a theoretically flat sidelobe level at an open fraction of
$\sim$50\,\%. Gottesman and Fenimore \cite{Gottesman1989} extended this to the Modified
Uniformly Redundant Array (MURA) for prime-order square arrays; the cyclic cross-correlation of
a MURA with its balanced $\pm1$ decoder gives a theoretically perfect point spread function (PSF)
with zero sidelobes (see also the survey of URA constructions by Busboom et al.\ \cite{Busboom1998}).
MURA-based coded apertures have been used in space astronomy
\cite{Ubertini2003,Barthelmy2005,Godet2014}, on balloon platforms
\cite{Braga1991}, and in terrestrial nuclear imaging
\cite{Kaissas_MURA,Brown2023}. A 1.5D double-camera geometry that recovers the full 2D
sky image has also been studied \cite{Feroci2012,inTZand2026}.

The image quality of a coded aperture system depends on how faithfully the physical mask
reproduces the ideal pattern. Because the reconstruction is a global cyclic cross-correlation,
even a local fabrication defect spreads as structured sidelobe noise over the whole decoded
field. The effect of non-ideal hardware on image quality has been studied in several contexts.
For INTEGRAL/IBIS, detector dead zones and gaps between modules were found to distort the
reconstructed PSF, and a pixel-area-weighted balanced decoding was developed to reduce these
effects \cite{Gros2003}. Fitting the PSF within an iterative source-removal procedure has also
been used to improve source detection and localisation in wide-field coded-mask images, as on
the SIGMA telescope \cite{Goldwurm1995}. For MPO lobster-eye arrays, Li et al. \cite{Li2021}
identified channel tilt and cross-sectional distortion as the main error sources, and showed
with X-ray measurements and ray tracing that these geometric imperfections explain the observed
PSF broadening. Ground calibration of the LEIA and Einstein Probe WXT modules likewise attributed
the residual PSF deviations to imperfect pore shapes and alignment \cite{Cheng2024,Cheng2025}.
For the SVOM/MXT telescope, tolerances on the MPO assembly were derived, showing that
sub-arcminute alignment and micrometre-level accuracy of the support frame are needed to reach
the required angular resolution \cite{LeDuigou2017,Gotz2023}. For lead-glass MURA masks,
however, there is still no quantitative relation between specific geometric deviations and their
effect on the image, and no criterion for how tightly each type of error has to be controlled to
approach the theoretical PSF. We therefore developed a systematic characterisation and
calibration method for our fabricated mask, and found afterwards that it can also be applied to
conventional metallic coded apertures and to MPO arrays.

In this work we develop and test the lead-glass microchannel MURA coded aperture as a
lightweight imaging payload for compact X-ray satellites. Starting from fabrication, we
characterise the manufacturing precision of the mask with an automated morphological
recognition pipeline and quantify how four classes of geometric imperfection propagate into the
reconstruction sidelobes. Based on this characterisation, we build a calibration-informed,
Wiener-regularised inverse decoder that uses the measured aperture geometry directly, and show
that the fabrication-limited imaging floor can be approached without a dedicated calibration
exposure. Finally, we verify the end-to-end performance with Geant4 Monte Carlo simulations of a
realistic SXI observation of the Crab Nebula, which connects the laboratory metrology to the
expected in-orbit performance.

\section{Method design}
\label{sec:instrument}

\subsection{SXI design}

\begin{figure}[htbp]
  \centering
  \includegraphics[width=\textwidth]{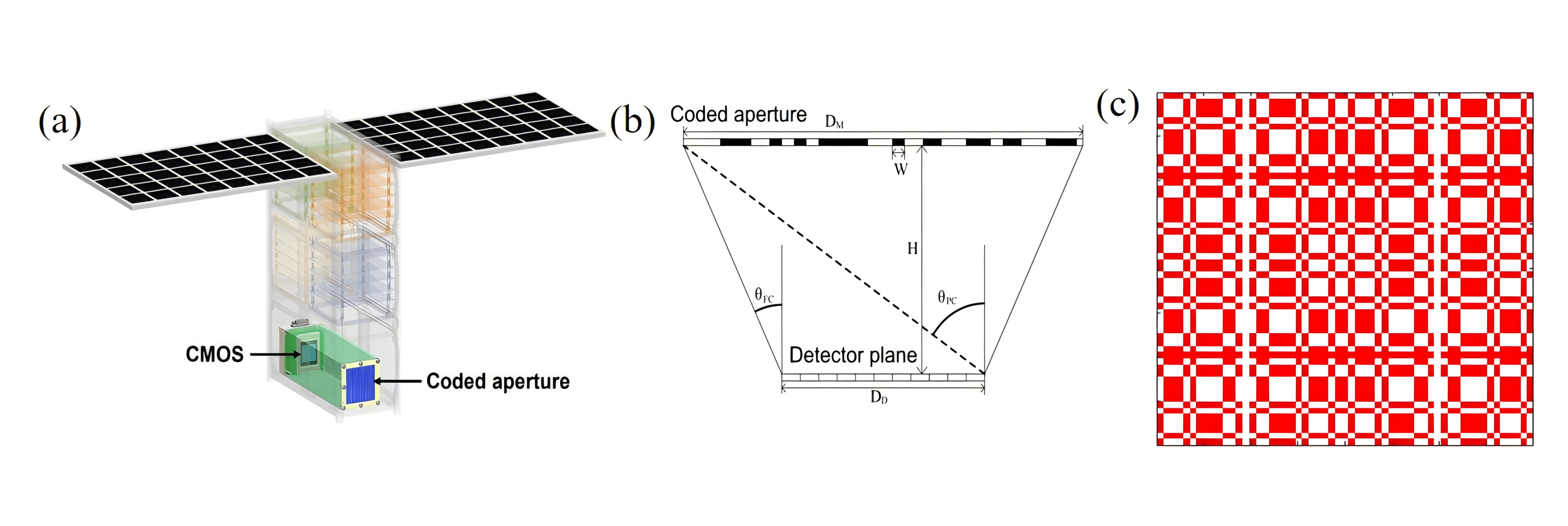}
  \caption{SXI instrument overview.
           (a)~Structural layout of the coded-mask telescope module.
           (b)~Cross-sectional imaging geometry defining the fully and partially coded fields
           of view.
           (c)~The $57\times57$ extended MURA pattern used as the physical mask layout.}
  \label{fig:sxi}
\end{figure}

The Soft X-ray Imager (SXI) is designed as a lightweight, self-supporting coded-mask module that
can be flown as a compact narrow-field companion to a wide-field gamma-ray or X-ray monitor on a
small-satellite platform. It provides independent arcminute-scale localisation and pointed
monitoring of soft X-ray sources, for example transients and persistent binaries concentrated
towards the Galactic Centre region, which a wide-field instrument alone can only trigger on and
localise coarsely \cite{Zhang2026SXI}. Figure~\ref{fig:sxi} shows the overall layout of the SXI
module. The payload design parameters corresponding to Figure~\ref{fig:sxi}b are summarised in
Table~\ref{tab:sxi_params}. The instrument integrates a lead-glass MURA coded mask with a CMOS
position-sensitive detector on a 6U CubeSat platform, with a total module mass below 1\,kg
\cite{G400Wang_2019,G400camera}. The $57\times57$ extended MURA pattern used as the physical mask
layout is shown in Figure~\ref{fig:sxi}c \cite{Zhang2026SXI}.

Lead-glass microchannel technology provides a lightweight, self-supporting alternative to
conventionally machined or photo-chemically etched metallic-foil coded masks. In this process,
square glass core rods are co-drawn, hot-press fused, and selectively etched to open the
channels, following the same fabrication route as micropore optic (MPO) arrays in lobster-eye
X-ray telescopes \cite{Yuan2018,Angel1979,Li2022PASP}. The high-PbO cladding composition
($\mathrm{PbO}\gtrsim 35\,\%$) absorbs penetrating hard X-rays efficiently, while the resulting
bulk density of $\sim$3.7\,g\,cm$^{-3}$, roughly five times lower than that of tungsten, yields
a self-supporting mask with a measured mass of only 2.7\,g, compatible with tight
small-satellite mass budgets \cite{Zhang2026SXI}.

\begin{table}[htbp]
\caption{Key design parameters of the SXI module}
\label{tab:sxi_params}
\begin{tabular}{@{}lcl@{}}
\toprule
Parameter & Symbol & Value \\
\midrule
Mask dimension        & $D_M$       & $40\,\mathrm{mm} \times 40\,\mathrm{mm}$ \\
Detector dimension    & $D_D$       & $22.528\,\mathrm{mm} \times 22.528\,\mathrm{mm}$ \\
Mask--detector separation & $H$     & $\sim16$\,cm \\
Mask cell size        & $W$         & $0.71$\,mm \\
FCFOV half-angle      & $\theta_{\mathrm{FC}}$ & $\pm3.93^\circ$ \\
PCFOV half-angle      & $\theta_{\mathrm{PC}}$ & $\pm11.65^\circ$ \\
\botrule
\end{tabular}
\end{table}

\subsection{Lead-glass MURA coded mask encoding}

The binary aperture matrix $A_{29} \in \{0,1\}^{p \times p}$ is constructed via the
quadratic residue rule (Figure~\ref{fig:sxi}c):
\begin{equation}
  A_{29}[i,j] =
  \begin{cases}
    0 & i = 0 \\
    1 & j = 0,\; i \neq 0 \\
    1 & C_i \cdot C_j = 1 \\
    0 & \text{otherwise}
  \end{cases}
  \label{eq:mura_def}
\end{equation}
where $C_k = 1$ if $k$ is a quadratic residue modulo $p$ and $C_k = -1$ otherwise. The
pattern contains exactly $(p+1)/2 = 15$ open elements per row and column, giving an open
fraction of approximately 50.1\%. For the full $p\times p$ mask, the open-aperture fraction
is $(p^2+1)/(2p^2)$, corresponding to 50.06\% for $p=29$.

Based on this MURA definition, we fabricated two generations of lead-glass coded masks by
thermally drawing square glass core rods and cladding tubes, arranging the fibres according
to the MURA pattern, hot-press fusing the assembly into a monolithic block, slicing into
plates, and selectively etching the core material to open the channels. The physical mask
layout follows the $57 \times 57$ extended MURA pattern $E_{57}$ (Figure~\ref{fig:sxi}c),
obtained by periodically tiling $A_{29}$ with a half-period offset $h = 14$:
\begin{equation}
  E_{57}[i,j] = A_{29}\!\bigl[(i - h - 1)\bmod p,\;(j - h - 1)\bmod p\bigr]
  \label{eq:extension}
\end{equation}
A key property of $E_{57}$ is that any $29 \times 29$ sub-window extracted at logical offset
$(r_0, c_0)$ is exactly a two-dimensional cyclic shift of $A_{29}$:
\begin{equation}
  E_{57}[r_0+i,\;c_0+j] = T_{r_0,c_0}(A_{29})[i,j]
  \label{eq:shift}
\end{equation}
Because cyclic cross-correlation is shift-invariant, every such sub-window retains the full
MURA property and can be decoded by the same $G_{29}$, yielding a PSF of identical
theoretical quality. This shift-invariance is exploited in the sub-window partitioning
strategy described in Section~\ref{subsec:method_eval}.

\begin{figure}[htbp]
  \centering
  \includegraphics[width=\textwidth]{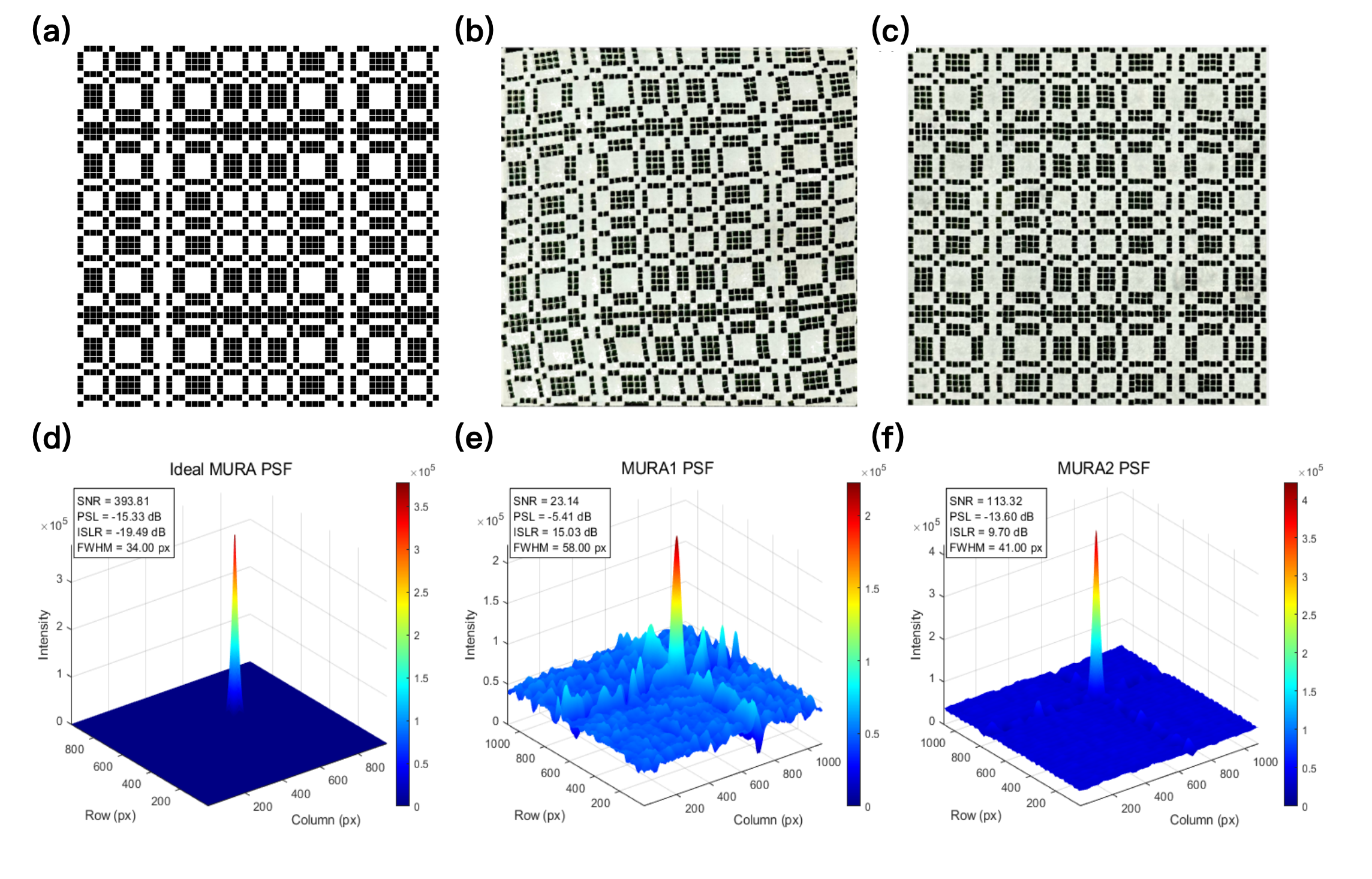}
  \caption{Mask realisations and decoded PSF comparison.
           In panels (a)--(c), black regions represent open channels (transparent to X-rays), whereas white regions represent opaque glass walls.
           (a--c)~Ideal reference mask and microscopy images of the two fabricated mask
           generations.
           (d--f)~Decoded PSFs obtained by FFT cyclic cross-correlation with the ideal balanced
           decoder. The ideal mask gives a compact main peak, while the fabricated masks show
           structured sidelobes caused by fabrication errors. The positive background offset in panels (e) and (f) arises because the measured physical aperture maps have a lower open fraction and finite-wall transmission deviations relative to the ideal balanced kernel; after peak normalisation, the residual DC component appears as a positive bias rather than a zero-mean sidelobe floor.}
  \label{fig:mask}
\end{figure}

The remaining cladding lattice has a typical wall width of 0.061\,mm, and the finished mask
mass is only 2.7\,g. However, the multi-step thermal and chemical process inevitably
introduces geometric imperfections: fibre diameter variations arising from tension
non-uniformity during drawing, global array tilt caused by non-uniform hot-press temperature,
and irregular channel-wall profiles from anisotropic chemical etching.
Figure~\ref{fig:mask}a--c shows the ideal reference mask MURA$_0$ alongside microscopy
images of the two physical fabrication generations MURA$_1$ and MURA$_2$. In panels (a)--(c),
black regions represent open channels (transparent to X-rays), whereas white regions represent
opaque glass walls. Comparing the three panels reveals differences in aperture regularity;
however, as demonstrated below, the actual imaging consequences of these imperfections cannot
be assessed from visual inspection alone.

\subsection{Coded-mask decoding and imaging quality}
\label{subsec:decoding}

The MURA balanced decoding matrix $G_{29} \in \{+1,-1\}^{p\times p}$ is defined as
\cite{Gottesman1989}:
\begin{equation}
  G_{29}[i,j] =
  \begin{cases}
    +1 & A_{29}[i,j] = 1 \\
    -1 & A_{29}[i,j] = 0
  \end{cases}
  \label{eq:G_def}
\end{equation}
By construction, the cyclic cross-correlation of $A_{29}$ with $G_{29}$ satisfies
$A_{29} \mathbin{\star_{\mathrm{cyc}}} G_{29} = \tfrac{p+1}{2}\,\delta$
\cite{Gottesman1989}, so an ideal mask yields a theoretically perfect PSF with zero
sidelobes. Reconstruction is performed in the Fourier domain via pixel-level cyclic
cross-correlation \cite{Gottesman1989}, which evaluates the discrete cyclic convolution
efficiently and exactly on the detector grid:
\begin{equation}
  \hat{S} = \mathcal{F}^{-1}\!\bigl[\mathcal{F}(D)\cdot\overline{\mathcal{F}(G_{\mathrm{up}})}\bigr]
  \label{eq:fft_decode}
\end{equation}
where $G_{\mathrm{up}}$ is the pixel-level upsampled decoding matrix obtained by expanding
each element of $G_{29}$ into a $b \times b$ block of identical $\pm1$ values, and $D$ is
the detector image.

Writing the realised aperture function as
$A_{\mathrm{real}} = \alpha \cdot T_{r_0,c_0}(A_{29}) + \Delta A$,
where $\alpha = s^2/b_0^2$ accounts for the finite lattice wall width and $\Delta A$
represents fabrication errors, with $s$ the actual open-channel width in pixels (after
subtracting the wall thickness) and $b_0$ the nominal cell period in pixels so that
$\alpha = (s/b_0)^2$ is simply the areal open fraction of a single unit cell, the decoded
image decomposes as:
\begin{equation}
  \hat{S} = \underbrace{\alpha\,b^2\cdot\tfrac{p+1}{2}\,\delta'}_{\text{signal peak}}
            + \underbrace{\Delta A \mathbin{\star_{\mathrm{cyc}}} G_{\mathrm{up}}}_{\text{fabrication-error sidelobes}}
  \label{eq:psf_decomp}
\end{equation}
Here $\delta'$ denotes the finite-pixel, broadened version of the ideal Kronecker delta.
The sidelobe term $\Delta A \mathbin{\star_{\mathrm{cyc}}} G_{\mathrm{up}}$ reveals that any
local fabrication deviation propagates \emph{non-locally} into the entire reconstructed field
through the global cyclic cross-correlation: a geometric imperfection in a single fibre
affects the full decoded image rather than a localised region. Figure~\ref{fig:mask}d--f
demonstrates this effect directly: the ideal MURA$_0$ produces a clean delta-like peak,
whereas MURA$_1$ and MURA$_2$ exhibit elevated and spatially structured sidelobe fields
whose severity tracks the degree of fabrication imperfection visible in panels a--c. MURA$_1$
is visibly worse than MURA$_2$, but the quantitative extent of the degradation and its impact
on decoded PSF quality cannot be reliably assessed by visual inspection alone. This motivates
the development of a systematic method for evaluating imaging quality and its relationship to
fabrication error, presented in the following sections.

\subsection{Fabrication-error evaluation method}
\label{subsec:method_eval}

The PSF comparison in Figure~\ref{fig:mask} establishes that fabrication errors have
measurable imaging consequences that are invisible to the naked eye, motivating a systematic
quantitative evaluation framework. This framework serves two purposes: selecting the
highest-quality mask by quantifying geometric deviations that cannot be judged visually, and
identifying which fabrication steps have the greatest impact on imaging performance.

To characterise fabrication errors, we select four geometric parameters that each trace to a
distinct fabrication step and enter $\Delta A$ through a different physical mechanism:
comprehensive tilt angle $\theta$ (global array drift from hot-press fusion; throughout this
paper, the terms ``tilt angle'', ``composite slope error'', and $\theta$ refer to the same
scalar quantity), area coefficient of variation $CV = \sigma_A/\bar{A}$, where $\sigma_A$ is
the standard deviation and $\bar{A}$ the mean of the fibre cross-sectional areas measured
within the sub-window (fibre-size dispersion from thermal drawing tension non-uniformity),
circularity $C = 4\pi A/P^2$, where $P$ is the perimeter of the fibre cross-section boundary
(edge irregularity from anisotropic chemical etching), and solidity $S = A/A_{\mathrm{convex}}$,
where $A_{\mathrm{convex}}$ is the area of the convex hull enclosing the cross-section (wall
concavities from localised over-etching). For an ideal square aperture, $C = \pi/4 \approx
0.785$ and $S = 1$; lower values in both cases indicate degradation from the ideal geometry.
Detailed definitions and measurement procedures are given in Section~\ref{sec:fabrication}.

Since each sub-window of $E_{57}$ is a valid cyclic shift of $A_{29}$ (Eq.~\ref{eq:shift}),
it constitutes an independent aperture realisation with its own local fabrication error
profile. Decoding each sub-window with the ideal $G_{29}$, rather than a locally
calibrated decoder, preserves the full sidelobe degradation of Eq.~(\ref{eq:psf_decomp})
and makes it directly attributable to $\Delta A$. We evaluate imaging quality by three
metrics computed from the decoded PSF:
\begin{itemize}
  \item \textbf{Detection significance} (SNR):
    \begin{equation}
      \mathrm{SNR} = \frac{S_{\mathrm{peak}} - \mu_{\mathrm{bg}}}{\sigma_{\mathrm{bg}}}
      \label{eq:snr}
    \end{equation}
    where $S_{\mathrm{peak}}$ is the PSF main-peak amplitude and $\mu_{\mathrm{bg}}$,
    $\sigma_{\mathrm{bg}}$ are the mean and standard deviation of the sidelobe field outside
    the main lobe. SNR measures the detectability of a point source against the reconstruction
    background.
  \item \textbf{Peak sidelobe level} (PSL, dB):
    \begin{equation}
      \mathrm{PSL} = 20\log_{10}\!\left(\frac{\max|\varepsilon|}{S_{\mathrm{peak}}}\right)
      \label{eq:psl}
    \end{equation}
    where $\varepsilon = \Delta A \mathbin{\star_{\mathrm{cyc}}} G_{\mathrm{up}}$ is the
    fabrication-error sidelobe field of Eq.~(\ref{eq:psf_decomp}). PSL measures the
    worst-case reconstruction artefact relative to the main peak; more negative values
    indicate a cleaner PSF.
  \item \textbf{Integrated sidelobe ratio} (ISLR, dB):
    \begin{equation}
      \mathrm{ISLR} = 10\log_{10}\!\left(\frac{E_{\mathrm{side}}}{E_{\mathrm{main}}}\right)
      \label{eq:islr}
    \end{equation}
    where $E_{\mathrm{main}}$ is the energy in a $3\times3$ pixel window centred on the PSF
    peak and $E_{\mathrm{side}}$ is the total energy in the remainder of the decoded frame.
    ISLR captures the cumulative effect of distributed fabrication errors and shows the
    strongest correlation with the fabrication parameters.
    Here $E_{\mathrm{main}}$ and $E_{\mathrm{side}}$ denote the sums of squared reconstruction
    amplitudes in the respective regions; because the decoded frame $\hat{S}$ is normalised to
    unit peak before metric computation, these quantities are dimensionless energy-like ratios
    rather than physical photon fluxes, and ISLR is independent of the absolute source
    brightness.
\end{itemize}

\begin{figure}[htbp]
  \centering
  \includegraphics[width=\textwidth]{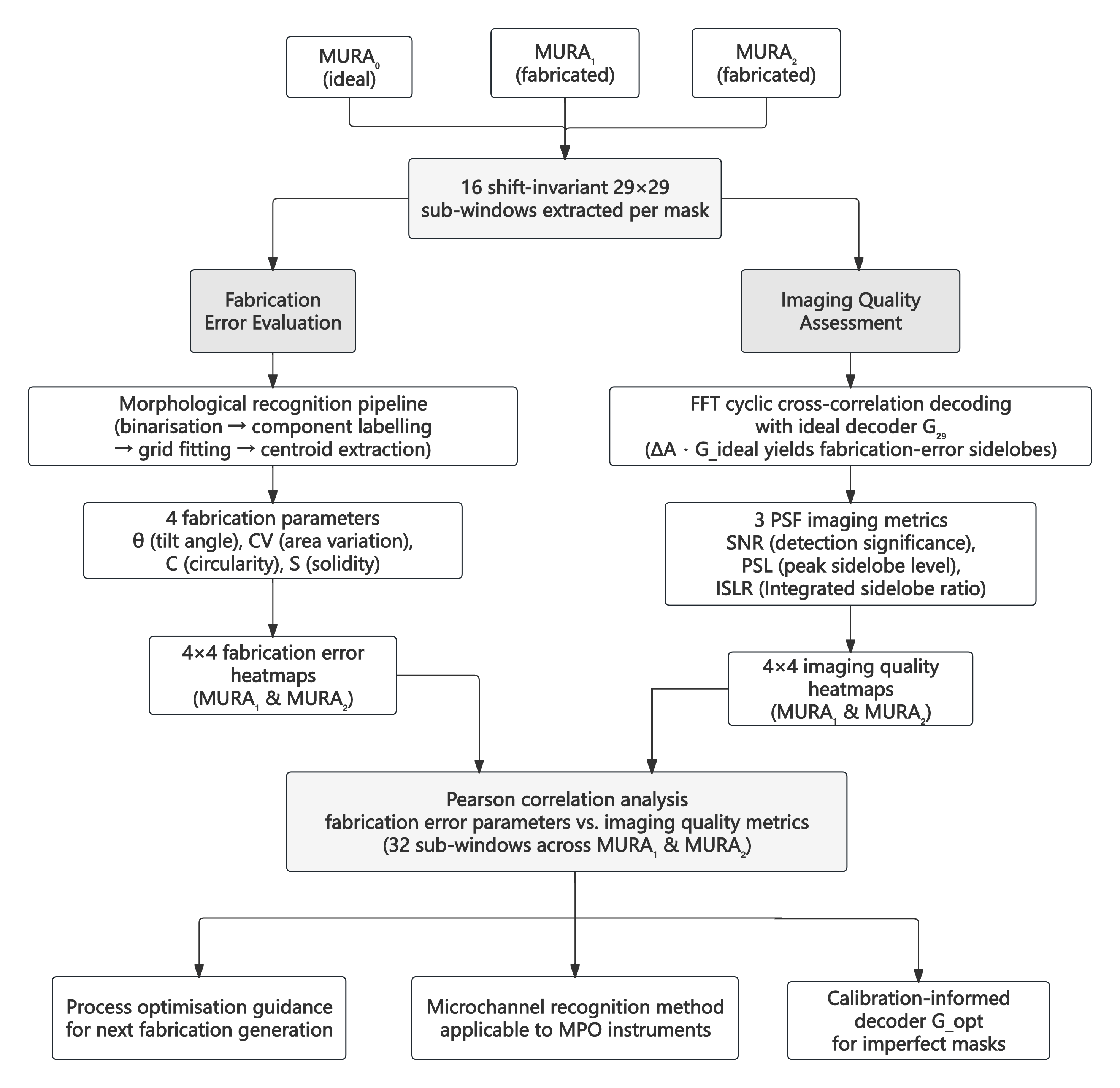}
  \caption{Overall evaluation workflow.
           The ideal and fabricated MURA masks are divided into shift-equivalent sub-windows.
           Fabrication quality is evaluated from microscopy-derived geometric parameters, while
           imaging quality is evaluated from FFT-decoded PSFs. Correlation analysis then links
           the two tracks and identifies the dominant fabrication errors.}
  \label{fig:workflow}
\end{figure}

Only two physical mask generations are available, which alone would provide insufficient
statistical power for a meaningful correlation analysis. We therefore exploit the
shift-invariance of $E_{57}$: at logical step sizes of $\{0, 9, 19, 28\}$ cells in each
direction, sixteen non-redundant $29 \times 29$ sub-windows are extracted from each physical
mask, yielding 32 independent data points across the two generations. Each sub-window
provides an independent set of the four geometric parameters and three imaging metrics, which
are then analysed by Pearson correlation to establish the fabrication--imaging hierarchy. The
full evaluation workflow is summarised in Figure~\ref{fig:workflow}.

\section{Fabrication quality evaluation}
\label{sec:fabrication}

As established in Section~\ref{sec:instrument}, fabrication errors enter the reconstruction
through the sidelobe term $\Delta A \mathbin{\star_{\mathrm{cyc}}} G_{\mathrm{up}}$, which
non-locally redistributes error energy across the entire decoded field. Visual inspection of
mask microscopy images is insufficient to judge fabrication quality: the two physical
generations MURA$_1$ and MURA$_2$ show visible differences in Figure~\ref{fig:mask} (MURA$_1$
exhibits pronounced fibre-size variation and array tilt relative to MURA$_2$), yet the
quantitative extent of this degradation and its impact on decoded PSF quality cannot be
reliably judged from visual inspection alone. A systematic quantitative evaluation is therefore
required.

\begin{figure}[htbp]
  \centering
  \includegraphics[width=\textwidth]{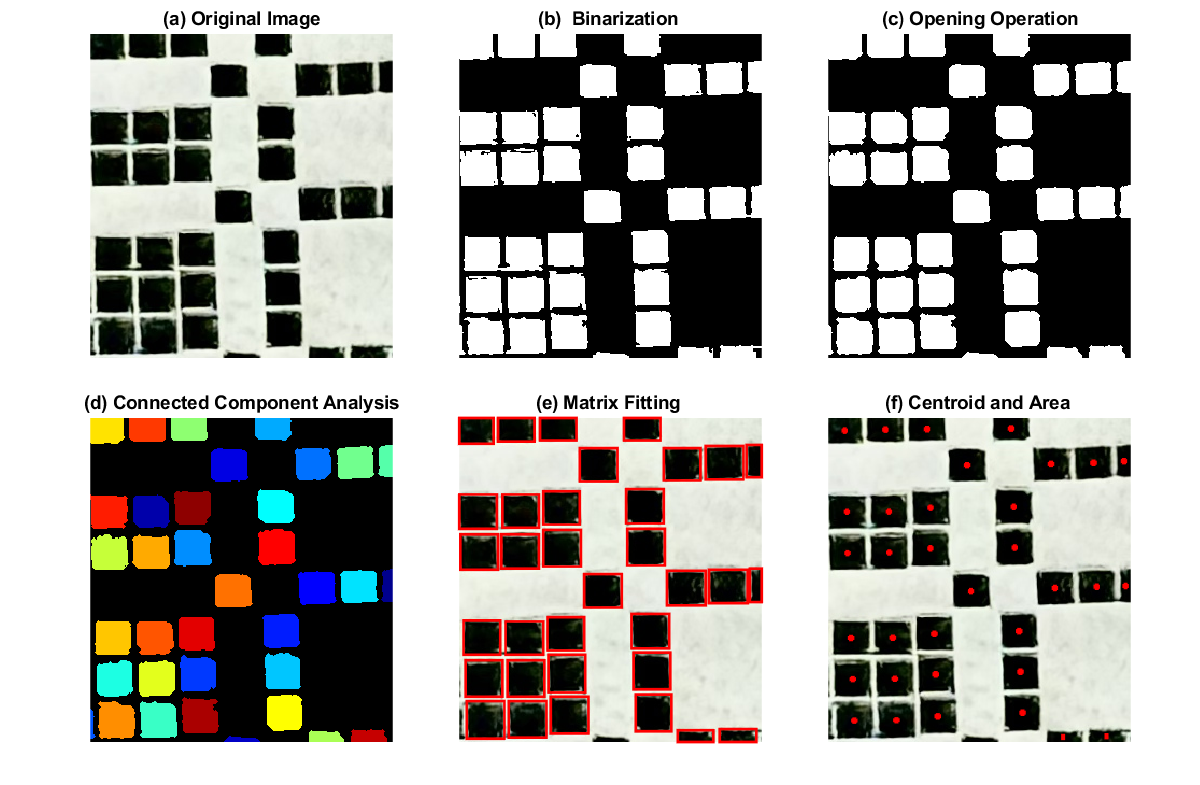}
  \caption{Morphological recognition pipeline for a representative microscopy sub-window.
           Panels (a)--(f) show binarisation, morphological opening, connected-component
           labelling, centroid extraction, MURA lattice registration, and the final
           centroid/area measurements, respectively.}
  \label{fig:pipeline}
\end{figure}

We apply a six-stage morphological recognition pipeline to high-resolution microscopy
images of each physical mask (Figure~\ref{fig:pipeline}): adaptive binarisation, a locally
adaptive thresholding method that compensates for uneven illumination \cite{Bradley2007};
morphological opening, i.e.\ erosion followed by dilation to remove isolated noise pixels and
smooth boundary fragments while preserving larger structures \cite{Serra1982};
connected-component labelling, which groups each spatially contiguous foreground region as a
distinct fibre cross-section; centroid extraction; MURA lattice registration by matrix fitting;
and final geometric measurement. The connected-component stage isolates each individual glass
fibre cross-section as a separate labelled region, from which the bounding box, pixel area,
perimeter, and convex hull are extracted. Figure~\ref{fig:pipeline} shows the segmentation and
centroid-identification procedure for a representative sub-region: each detected cross-section
is marked with its centroid and measured area, illustrating the per-fibre spatial resolution at
which geometric parameters are subsequently computed. Morphological opening may partially clip
large open regions near the image boundary, but such edge components are excluded from the
subsequent grid-fitting step and do not contribute to the sub-window parameter estimates. The
per-centroid pixel-area labels shown in the figure are omitted here for clarity, since the raw
pixel counts are used only as intermediate measurements and are not interpreted directly
without calibration.

\begin{figure}[htbp]
  \centering
  \includegraphics[width=\textwidth]{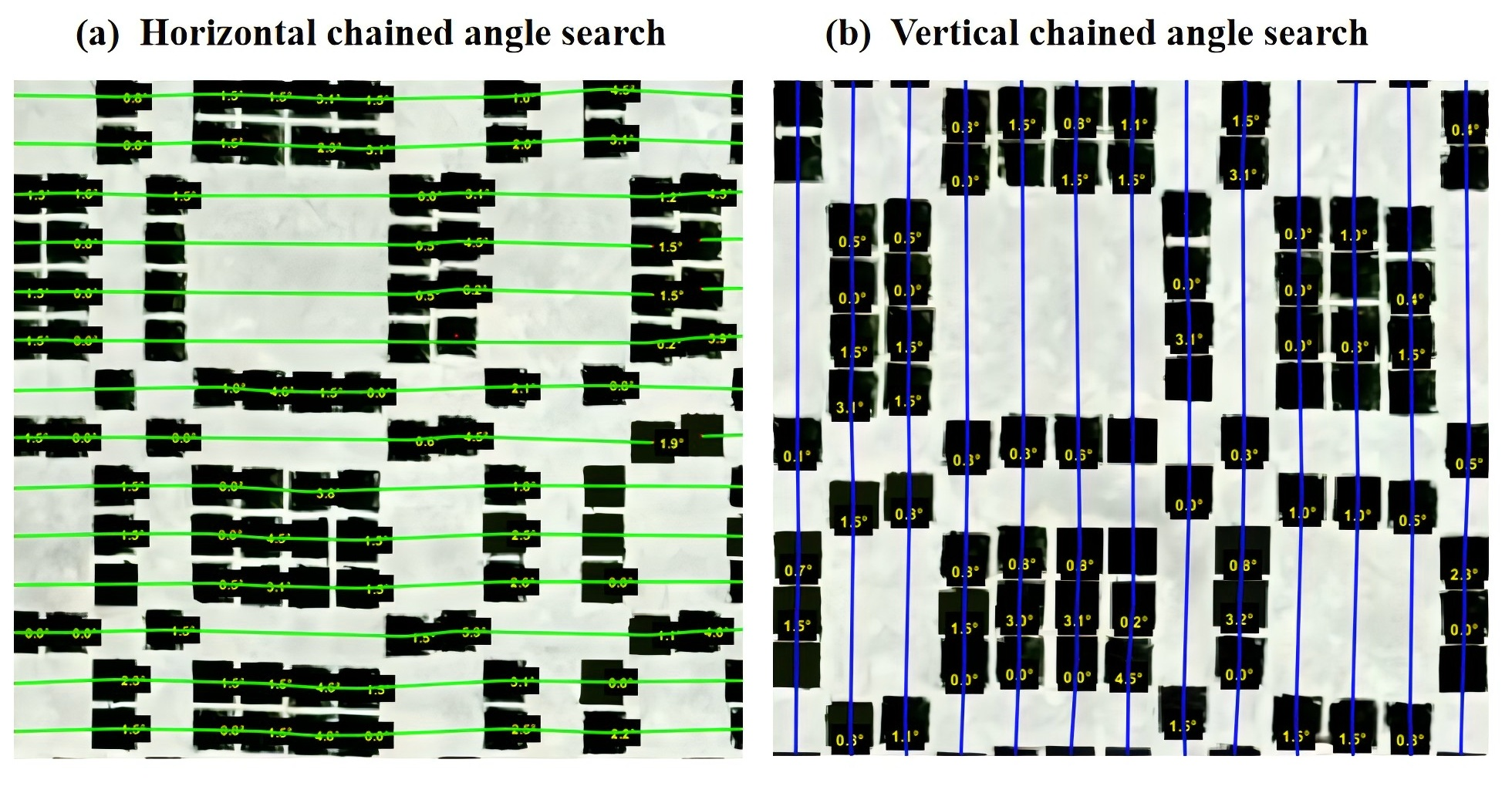}
  \caption{Tilt-angle chain-linking results for MURA$_1$.
           Horizontal and vertical centroid chains are fitted separately, and their angular
           deviations are combined into the comprehensive tilt angle used in the fabrication
           evaluation.}
  \label{fig:tilt}
\end{figure}

For the slope error parameter $\theta$, we employ a custom adaptive greedy chain-linking
algorithm that connects fibre centroids into row-wise and column-wise chains. The
algorithm operates with three jointly enforced constraints: an adaptive search radius
determined from the local centroid spacing distribution, a direction-angle gate
(an angular tolerance beyond which a chain is terminated), and a joint distance--angle
scoring function for candidate selection. Critically, the direction-angle threshold and
search radius are tuned independently for each mask generation based on its actual
distortion level, so that every centroid is correctly assigned to a chain without
spurious breaks. Because the algorithm is self-consistent by construction (it connects
all resolvable centroids under the adjusted parameters), it does not introduce a
measurement uncertainty beyond the $\pm1\arcdeg$ angular gate itself. Figure~\ref{fig:tilt}
shows the chain identification results for MURA$_1$: horizontal and vertical chains are
overlaid on the microscopy sub-region with the slope angle of each chain annotated.
$\theta$ is the length-weighted average of the horizontal and vertical chain
deviations, representing the overall array misalignment rather than a single directional
component.

\begin{figure}[htbp]
  \centering
  \includegraphics[width=\textwidth]{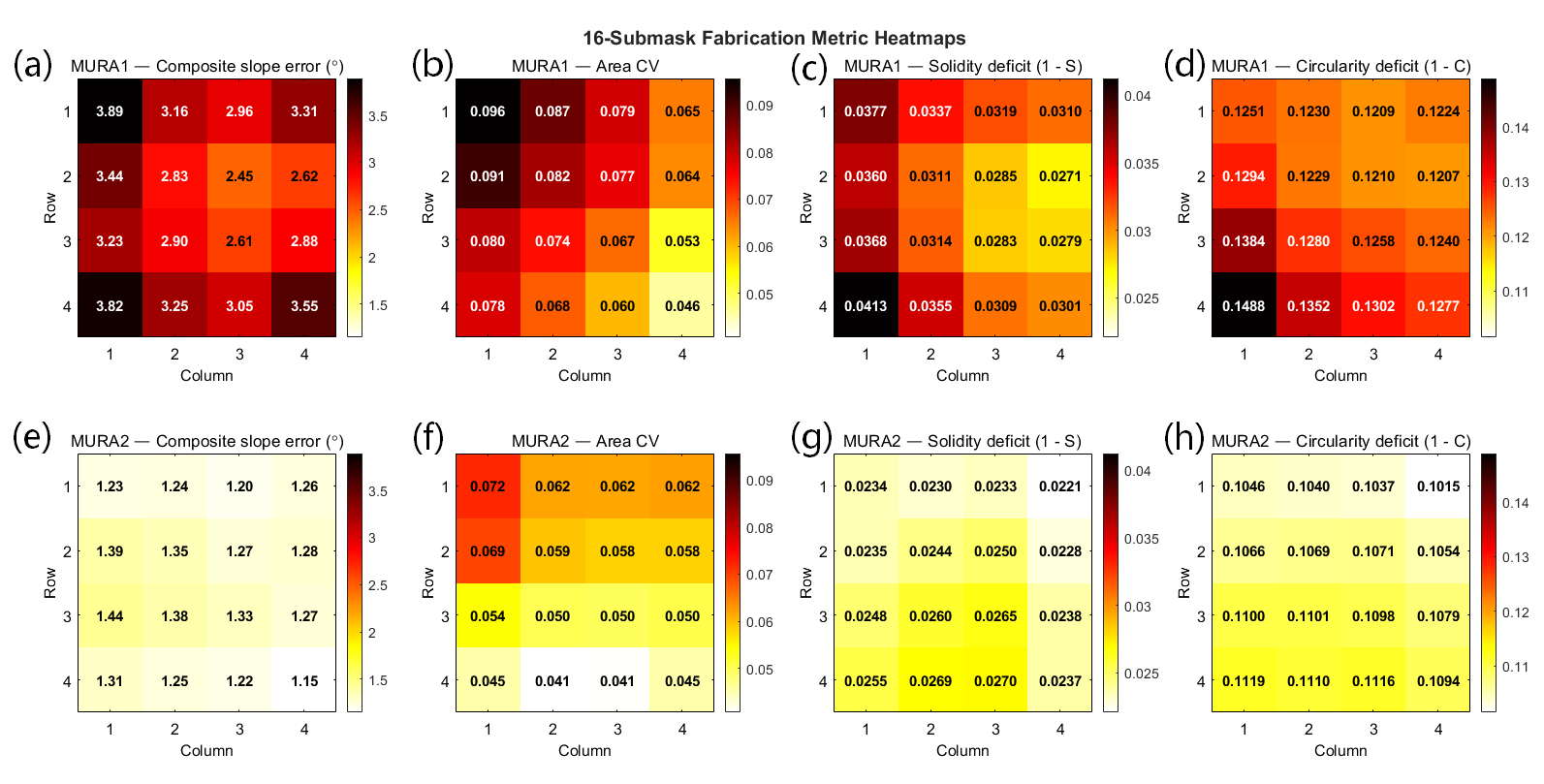}
  \caption{Fabrication-error heatmaps for the two lead-glass MURA masks.
           Each panel shows one of the four geometric fabrication parameters defined in Section~\ref{sec:instrument} (tilt angle $\theta$, area CV, circularity $C$, and solidity $S$), averaged over all fibre cross-sections within each $29\times29$ sub-window. To keep the colour mapping consistent across all four panels (warmer colours always indicating greater fabrication error), circularity and solidity are displayed as deficits, $1-C$ and $1-S$, rather than as their raw values; this is purely a display convention and does not alter the underlying fitted values or any subsequent correlation analysis, which uses the original $C$ and $S$.
           The maps summarise the four geometric parameters across shift-equivalent sub-windows
           and reveal spatial non-uniformity that is difficult to judge from microscopy images
           alone.}
  \label{fig:heatmaps}
\end{figure}

From these measurements, four fabrication-quality parameters ($\theta$, $CV$, $C$,
and $S$, as defined in Section~\ref{sec:instrument}) are extracted for each of the
sixteen shift-equivalent sub-windows per mask, producing the spatially resolved
$4\times4$ heatmaps in Figure~\ref{fig:heatmaps}.

\begin{figure}[htbp]
  \centering
  \includegraphics[width=\textwidth]{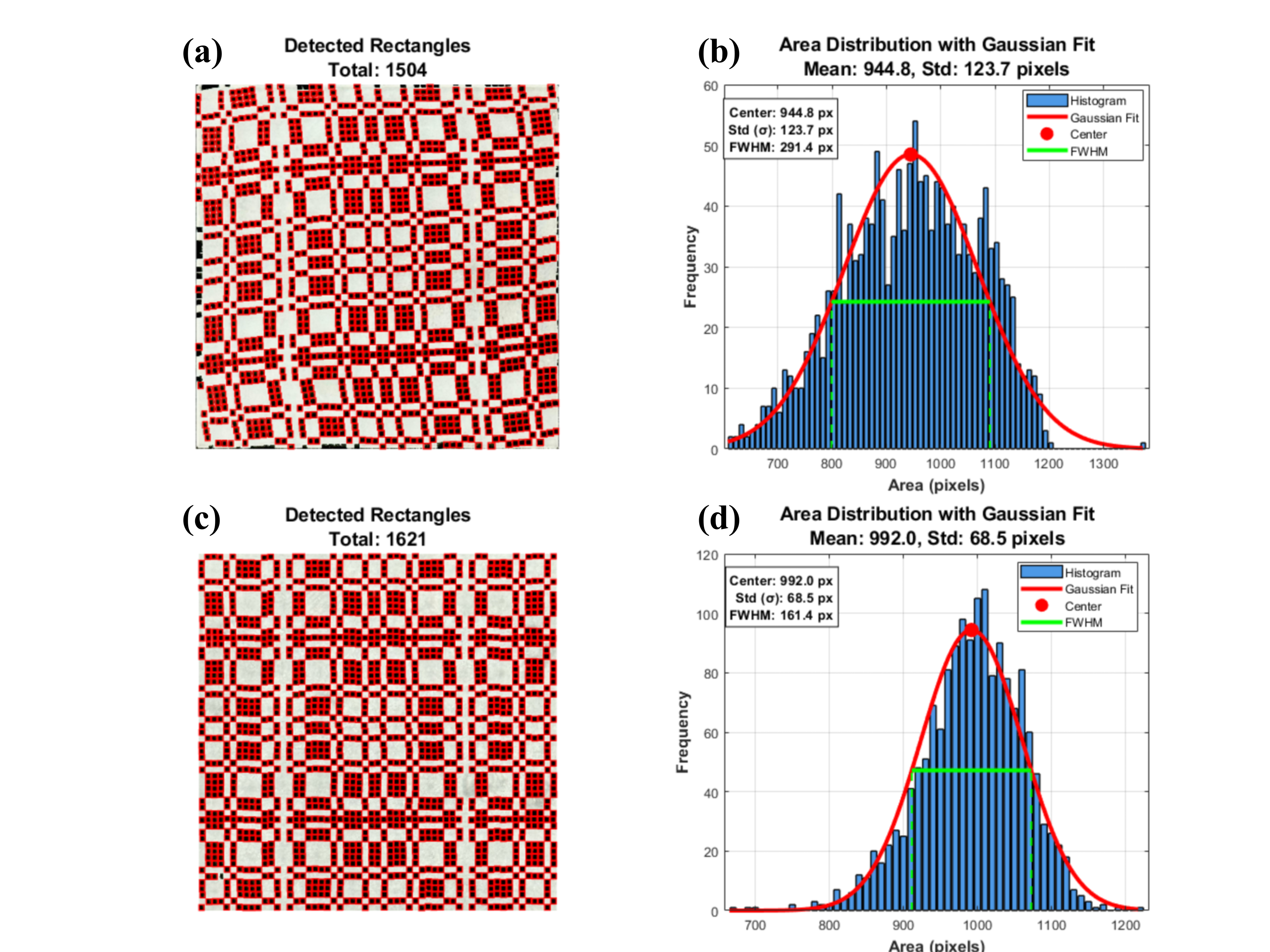}
  \caption{Fibre cross-sectional area distributions for the two mask generations.
           Detected channel outlines and histograms show that MURA$_1$ contains broader
           fibre-size variation and more oversized components, while MURA$_2$ has a narrower
           and more symmetric area distribution.}
  \label{fig:area_dist}
\end{figure}

\begin{itemize}
  \item \textbf{Slope error ($\theta$):}
        $\theta$ is the length-weighted mean of absolute angular deviations of fibre centroid
        chains from the ideal orthogonal grid, and mainly reflects global array drift caused
        by non-uniform temperature during hot-press fusion. As shown in
        Figure~\ref{fig:tilt} and Figure~\ref{fig:heatmaps}, MURA$_1$ shows visibly tilted
        centroid chains and a pronounced corner-biased spatial gradient, whereas MURA$_2$
        suppresses this drift and presents a more uniform slope field. This indicates that
        hot-press temperature control was substantially improved in the second fabrication
        run.

  \item \textbf{Area coefficient of variation ($CV=\sigma_A/\bar{A}$):}
        $CV$ quantifies fibre-size dispersion caused by tension non-uniformity during thermal
        drawing. The area distribution of MURA$_1$ is broader and more asymmetric, with
        oversized components associated with partial fibre adhesion, while MURA$_2$ shows a
        narrower and more symmetric distribution (Figure~\ref{fig:area_dist}). The heatmaps
        further show that MURA$_2$ reduces both the amplitude and the spatial variation of
        area non-uniformity.

  \item \textbf{Circularity ($C=4\pi A/P^2$):}
        $C$ measures edge-shape regularity and is mainly affected by anisotropic chemical
        etching. MURA$_1$ contains more distorted channel boundaries and stronger spatial
        variation, especially in the same regions where the slope error is large. MURA$_2$
        gives more regular apertures across the mask, suggesting improved etching uniformity.
        The measured circularity values (typically 0.87--0.89) exceed the ideal-square
        benchmark $C=\pi/4\approx0.785$; this is expected, since surface tension during
        thermal fibre drawing and hot-press fusion rounds the corners of the nominally
        square channel cross-section, and a rounded shape has a higher circularity than a
        sharp-cornered square of the same area. The deficit $1-C$ therefore remains a
        monotonic ``badness'' indicator relative to the as-drawn channel geometry, even
        though its absolute value differs from the idealised square-aperture benchmark.

  \item \textbf{Solidity ($S=A/A_{\mathrm{convex}}$):}
        $S$ captures inward wall notches and local concavities generated by over-etching.
        Its spatial trend is broadly consistent with circularity but emphasises concave
        boundary defects rather than overall edge roughness. MURA$_1$ therefore shows lower
        and less uniform solidity, while MURA$_2$ approaches the ideal square-channel
        morphology more closely.
\end{itemize}

Together, these four parameters form a spatially resolved fabrication-quality map that is
summarised in Figure~\ref{fig:heatmaps}. Each panel shows the value of one parameter
across the $4\times4$ grid of sub-windows. For tilt and CV, warmer colours correspond
to larger (worse) values; for solidity and circularity, the maps show $1-C$ and $1-S$
(deficits), so that warmer colours indicate larger deficits (worse quality), consistent with
the first two panels. The two rows correspond to MURA$_1$ (top) and MURA$_2$ (bottom). Several
spatial features are immediately apparent.
For MURA$_1$, the slope error exhibits a pronounced spatial gradient with the largest
values concentrated in the upper-left and lower-right corners. The largest errors are
consistently concentrated in the corner sub-regions of both masks, most prominently the
upper-left and lower-right corners of MURA$_1$, suggesting a systematic diagonal stress
gradient introduced during hot-press fusion, where thermal non-uniformity propagates from the
press boundaries inward. The area CV shows a broadly elevated and spatially variable pattern,
consistent with the wider fibre-size distribution seen in Figure~\ref{fig:area_dist}; and both
solidity and circularity are systematically lower and more variable, with the upper-left corner
showing the worst values. For MURA$_2$, all four parameters are not only improved in absolute
value but are also substantially more uniform across the mask, with residual gradients reduced
to a slight centre-to-edge trend. This spatial uniformity is itself a meaningful fabrication
quality indicator: a mask with uniform error distribution produces a spatially consistent PSF
across the full coded field of view, whereas a mask with large spatial gradients, such as
MURA$_1$, produces sub-regions of very different imaging quality that cannot all be
simultaneously optimised by a single decoding matrix. The heatmaps therefore serve a dual
purpose: they provide the independent variables for the fabrication--imaging correlation
analysis in Section~\ref{sec:imaging}, and they identify the spatial regions most in need of
targeted process improvement.

\section{Imaging quality assessment}
\label{sec:imaging}

With the fabrication error parameters and imaging quality metrics defined in
Section~\ref{sec:instrument}, and the morphological pipeline applied to both mask generations
in Section~\ref{sec:fabrication}, we now quantify the fabrication--imaging relationship.
Section~\ref{sec:imaging} proceeds in two steps: we first extend the PSF reconstruction to
all sixteen sub-windows per mask and establish the fabrication--imaging hierarchy through
Pearson correlation analysis (Section~\ref{sec:correlation}), then show that the same
pixel-level aperture map can be repurposed as a calibration-informed decoder and characterise
its photon-counting robustness through Monte Carlo simulation (Section~\ref{subsec:gopt}).

Reconstruction follows the pixel-level FFT cyclic-correlation formulation introduced in
Section~\ref{subsec:decoding} and Eq.~(\ref{eq:fft_decode}). The detector signal is
the deterministic binary aperture map obtained from the connected-component segmentation
(i.e.\ decoding is performed at full pixel resolution rather than at MURA's native $p\times p$
logical grid used by the traditional balanced decoder, with the pixel-level map upsampled
consistently with the mask's original per-cell design grid before decoding),
so the resulting PSF isolates geometric fabrication errors rather than photon-counting noise.
In this framework, fine-scale deviations such as centroid shifts, edge irregularities, and
wall notches contribute to the sidelobe term in Eq.~(\ref{eq:psf_decomp}). To establish
the baseline, an ideal MURA$_0$ mask is generated at the matching pixel scale; its SNR values
averaged over the central sub-windows define $\mathrm{SNR}_{\mathrm{ref}}$, against which all
MURA$_1$ and MURA$_2$ sub-window SNRs are normalised.

\subsection{Fabrication--imaging correlation}
\label{sec:correlation}

\begin{figure}[htbp]
  \centering
  \includegraphics[width=\textwidth]{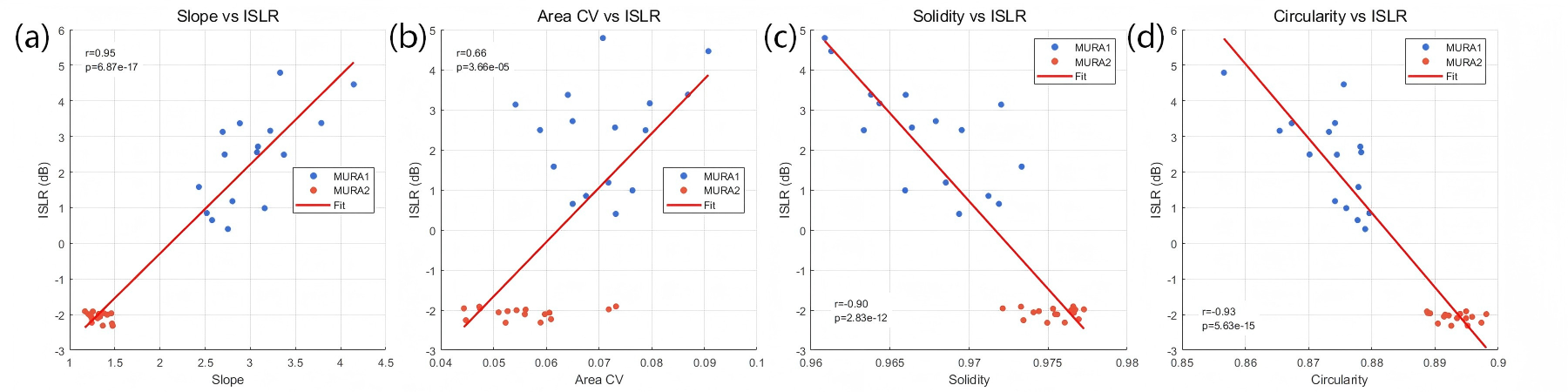}
  \caption{Fabrication parameters versus ISLR across all sub-windows.
           MURA$_1$ and MURA$_2$ are plotted together to show the full fabrication-quality
           range. The panels compare slope error, area variation, solidity, and circularity
           against integrated sidelobe energy, with regression lines indicating the dominant
           trends.}
  \label{fig:scatter}
\end{figure}

The PSF reconstruction is extended from the representative examples in
Figure~\ref{fig:mask}d--f to the full $4\times4$ set of sub-windows for both fabricated
masks. Figure~\ref{fig:scatter}
shows the relationship between each fabrication parameter and ISLR across all 32 sub-windows,
with MURA$_1$ and MURA$_2$ plotted together to reveal the full fabrication-quality dynamic
range. The slope metric gives the clearest separation: MURA$_1$ occupies the high-slope,
high-ISLR region, whereas MURA$_2$ clusters at low slope and low ISLR. Solidity and
circularity show the opposite trend, with higher shape regularity corresponding to lower
integrated sidelobe energy. Area CV remains positively associated with ISLR, but with larger
scatter, indicating that fibre-to-fibre area variation is a secondary contributor compared
with alignment and edge-shape errors. Pearson $r$ coefficients are reported throughout as the
primary correlation metric.

\begin{figure}[htbp]
  \centering
  \includegraphics[width=\textwidth]{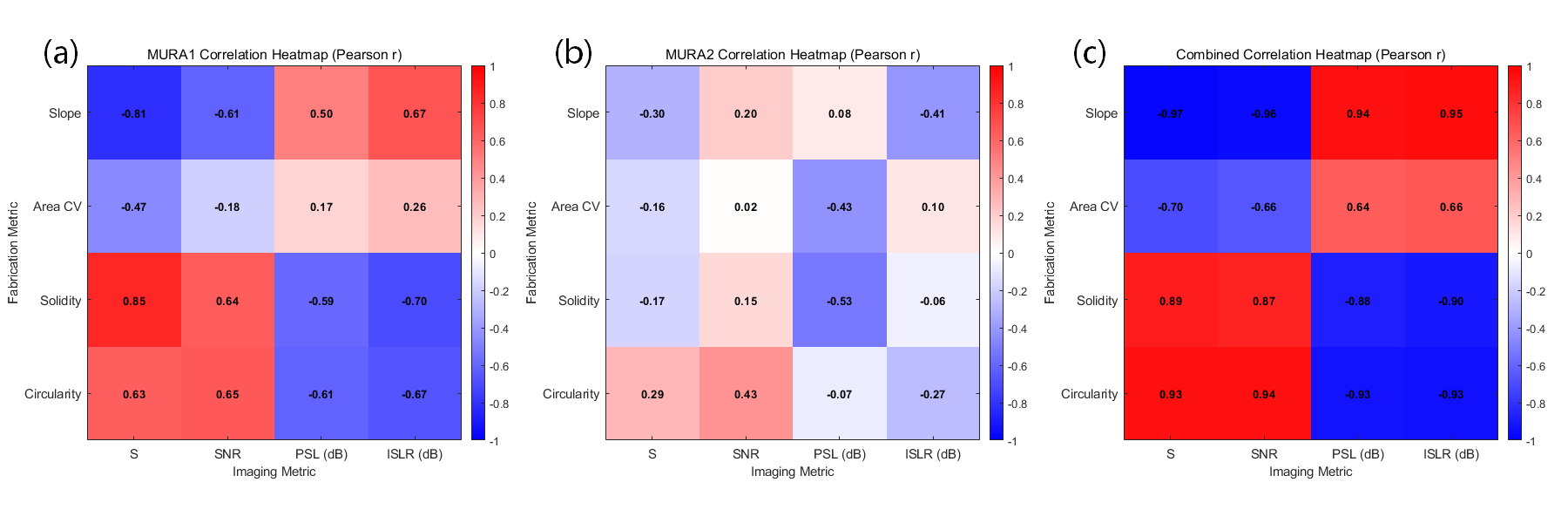}
  \caption{Pearson correlation matrices linking fabrication parameters to
           reconstructed PSF quality. The separate and combined matrices show that tilt has
           the strongest association with reconstruction degradation, followed by edge-shape
           metrics and then area variation.}
  \label{fig:corr_heatmap}
\end{figure}

Figure~\ref{fig:corr_heatmap} summarises the same relationships as Pearson correlation
matrices for MURA$_1$, MURA$_2$, and the combined dataset. Within MURA$_1$, tilt angle is the
strongest predictor of imaging quality, followed by solidity and circularity. Area CV shows
weaker associations ($|r|\leq0.47$). Within MURA$_2$, all correlations are weak
($|r|\leq0.53$), because the second-generation mask has both smaller errors and less spatial
variation. Combining both masks restores the full dynamic range: slope reaches $r=0.95$ with
ISLR ($p=6.87\times10^{-17}$), solidity reaches $r=-0.90$ ($p=2.83\times10^{-12}$),
circularity reaches $r=-0.93$ ($p=5.63\times10^{-15}$), and area CV remains moderate at
$r=0.66$ ($p=3.66\times10^{-5}$). This confirms that the fabrication--imaging hierarchy is
dominated by alignment error, followed by edge-shape regularity, with area dispersion as a
secondary effect.

\subsection{Fabrication-aware decoding matrix}
\label{subsec:gopt}

The correlation analysis above uses the ideal balanced decoder $G_{\mathrm{up}}$, which
treats the physical aperture as a perfect cyclic shift of $A_{29}$. When fabrication errors
are present, the residual sidelobe term $\Delta A \mathbin{\star_{\mathrm{cyc}}} G_{\mathrm{up}}$
degrades reconstruction. Since the morphological pipeline already provides a pixel-level
measurement of $A_{\mathrm{real}}$, we can instead construct a decoder matched to the actual
forward operator, without any additional calibration step.

\begin{figure}[htbp]
  \centering
  \includegraphics[width=\textwidth]{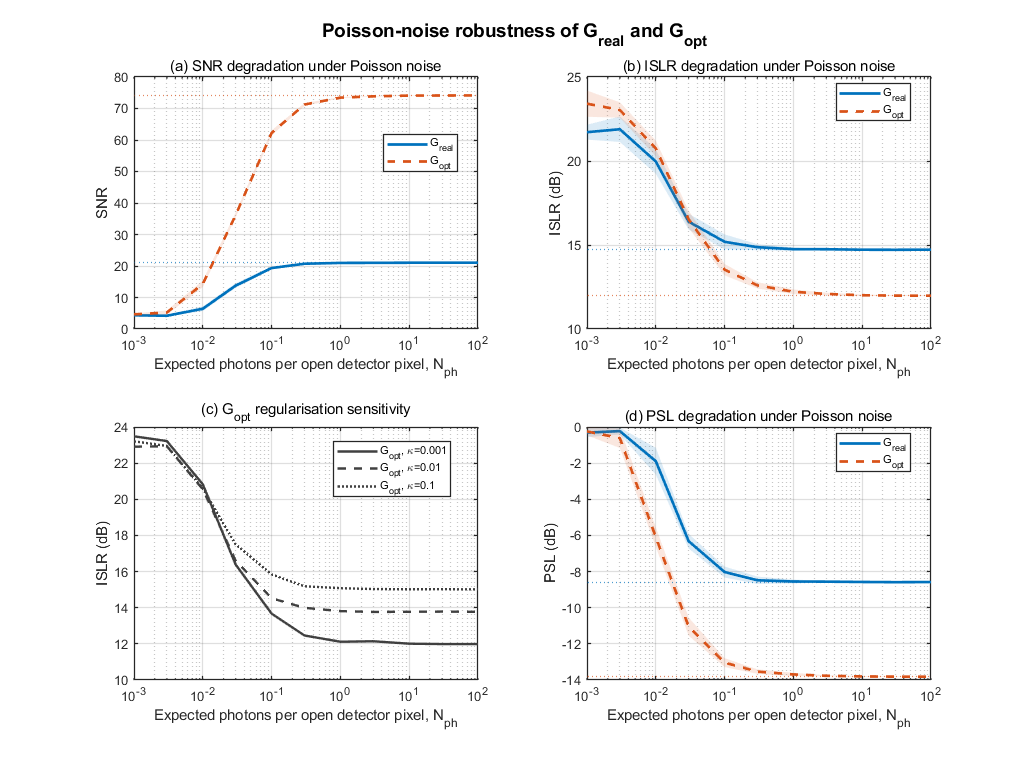}
  \caption{Poisson-noise robustness comparison between $G_{\mathrm{real}}$ (solid) and
           $G_{\mathrm{opt}}$ (dashed) as a function of expected photons per open pixel
           $N_{\mathrm{ph}}$; shaded bands show $\pm1\sigma$ across Monte Carlo trials.
           (a)~SNR: both decoders converge at low flux where shot noise dominates, and
           saturate toward their respective deterministic baselines at high flux, with
           $G_{\mathrm{opt}}$ reaching a substantially higher plateau.
           (b)~ISLR: $G_{\mathrm{opt}}$ outperforms $G_{\mathrm{real}}$ above a transition
           flux threshold, then converges to a lower fabrication-limited baseline.
           (c)~Regularisation sensitivity of $G_{\mathrm{opt}}$ for three values of $\kappa$;
           curves converge in the shot-noise regime and diverge at high flux.
           (d)~PSL: similar transition behaviour, with $G_{\mathrm{opt}}$ achieving better
           suppression at high photon counts.}
  \label{fig:poisson_scan}
\end{figure}

The forward imaging model is $D = A_{\mathrm{real}} \ast S + B$, where the convolution kernel
is the measured aperture function. Applying $G_{\mathrm{up}}$ inverts a mismatched kernel
($A_{29}$ instead of $A_{\mathrm{real}}$), introducing a systematic model error that
post-reconstruction denoising cannot fully remove. We therefore define the
\textit{fabrication-aware decoding matrix} $G_{\mathrm{opt}}$ as the regularised spectral
inverse of $A_{\mathrm{real}}$:
\begin{equation}
  \mathcal{F}(G_{\mathrm{opt}})[k] =
  \frac{\overline{\mathcal{F}(A_{\mathrm{real}})[k]}}{|\mathcal{F}(A_{\mathrm{real}})[k]|^2 + \lambda}
  \label{eq:gopt}
\end{equation}
where $\lambda = \kappa\max|\mathcal{F}(A_{\mathrm{real}})|^2$ is a Tikhonov regularisation
term. The dimensionless parameter $\kappa$ controls the bias--variance trade-off of the
inversion; $\kappa=10^{-3}$ is adopted, as it gives the lowest high-count ISLR without
instability in the regularisation sensitivity scan of Figure~\ref{fig:poisson_scan}(c).
The reconstruction follows Eq.~(\ref{eq:fft_decode}) with $G_{\mathrm{up}}$ replaced by
$G_{\mathrm{opt}}$.

The effective PSF of this reconstruction has transfer function
$|\mathcal{F}(A_{\mathrm{real}})|^2/(|\mathcal{F}(A_{\mathrm{real}})|^2+\lambda)$, which
approaches unity where the aperture has strong spectral power and attenuates only at
frequencies where $|\mathcal{F}(A_{\mathrm{real}})|^2\lesssim\lambda$, limiting noise
amplification without sacrificing resolution at well-sampled frequencies. For
comparison, we also evaluate a balanced decoder $G_{\mathrm{real}}$ built from
$A_{\mathrm{real}}$ via the majority-open-area rule at $29\times29$ logical resolution;
unlike $G_{\mathrm{opt}}$, it remains a correlation decoder and serves only as a baseline
isolating the benefit of full spectral inversion.

In summary, $G_{\mathrm{opt}}$ is an algorithmic contribution rather than a case-specific
correction: it is built directly from the measured aperture $A_{\mathrm{real}}$ delivered by
the morphological pipeline, so no additional calibration exposure is required. Its advantage
over the balanced decoder $G_{\mathrm{real}}$ is not confined to a single representative case,
but holds across the sub-window ensemble and across the independent Monte Carlo observation
realisations, giving a higher SNR and a lower ISLR and PSL once the photon flux is sufficient.
The two decoders converge only in the photon-starved limit, where Poisson noise rather than
fabrication error limits the reconstruction.

To assess the photon-flux regime in which the $G_{\mathrm{opt}}$ advantage is practically
meaningful, we perform a Monte Carlo Poisson simulation on the same sub-window. Each pixel
receives counts drawn from:
\begin{equation}
  D_{\mathrm{noisy}}[x,y] \sim
  \mathrm{Poisson}\!\left(N_{\mathrm{ph}} A_{\mathrm{real}}[x,y] + B_{\mathrm{bg}}\right)
  \label{eq:poisson_model}
\end{equation}
where $N_{\mathrm{ph}}$ is the expected photon count per open pixel and
$B_{\mathrm{bg}}=0.1$\,count\,pixel$^{-1}$ is a uniform background. The flux is swept over
$N_{\mathrm{ph}}=10^{-3}$--$10^2$; at the lowest point, only a few hundred photons are
detected across the entire sub-window. At each flux level, 20 independent realisations are
decoded with both $G_{\mathrm{real}}$ and $G_{\mathrm{opt}}$, and the three PSF metrics are
averaged. The regularisation sensitivity of $G_{\mathrm{opt}}$ is separately evaluated for
$\kappa\in\{10^{-3},10^{-2},10^{-1}\}$.

Figure~\ref{fig:poisson_scan} shows the degradation curves. Below
$N_{\mathrm{ph}}\lesssim10^{-2}$, all metrics are dominated by shot noise and the two decoders
are indistinguishable, consistent with the general result that reconstruction sophistication
confers no advantage when photon statistics dominate \cite{Kingston2020GI}. Above
$N_{\mathrm{ph}}\sim3\times10^{-2}$--$10^{-1}$, $G_{\mathrm{opt}}$ begins to outperform
$G_{\mathrm{real}}$ and saturates toward its fabrication-limited baseline, yielding an ISLR
advantage of $\sim$2.7\,dB and a PSL advantage of $\sim$5\,dB. The regularisation sensitivity
scan shows that $\kappa=10^{-3}$ gives the lowest high-count ISLR; all three $\kappa$ curves
converge in the shot-noise regime and diverge only once photon statistics are sufficient for
the inverse model to be resolved in the data \cite{Marcia2010CCA}.

This photon-flux threshold is directly relevant to the Crab Nebula scenario: a 100\,s
Geant4-simulated observation yields a detected source rate of 15.16\,counts\,s$^{-1}$,
corresponding to $N_{\rm ph}\approx4.3$ photons per open resolution element ($\sim$353 open
cells), well above the $N_{\rm ph}\gtrsim1$ threshold where $G_{\rm opt}$ realises most of
its ISLR and PSL advantage over $G_{\rm real}$. The conclusion is therefore not that
$G_{\rm opt}$ suppresses Poisson noise itself, but that it removes model-mismatch sidelobes
once the photon count is sufficient for fabrication errors, rather than counting statistics,
to become the dominant reconstruction limitation.

\subsection{Validation against Geant4-simulated observations}
\label{subsec:geant4_validation}

The Poisson model of Eq.~(\ref{eq:poisson_model}) isolates photon statistics under an
idealised, uniform background; it does not by itself show that a decoder built from the
measured aperture remains effective in an instrument-realistic observation. We therefore
performed full Geant4 Monte Carlo simulations of the SXI module, using the same 6U CubeSat
mass model, distant retrograde orbit (DRO) and background components (cosmic X-ray
background plus proton-induced background, SPENVIS/CREME86 particle-flux model) as the
companion SXI instrument paper \cite{Zhang2026SXI}. The on-axis scenario was simulated with
the measured aperture of the latest-generation mask (MURA$_2$): a 100\,s exposure
of the Crab Nebula.

\begin{figure}[htbp]
  \centering
  \includegraphics[width=\textwidth]{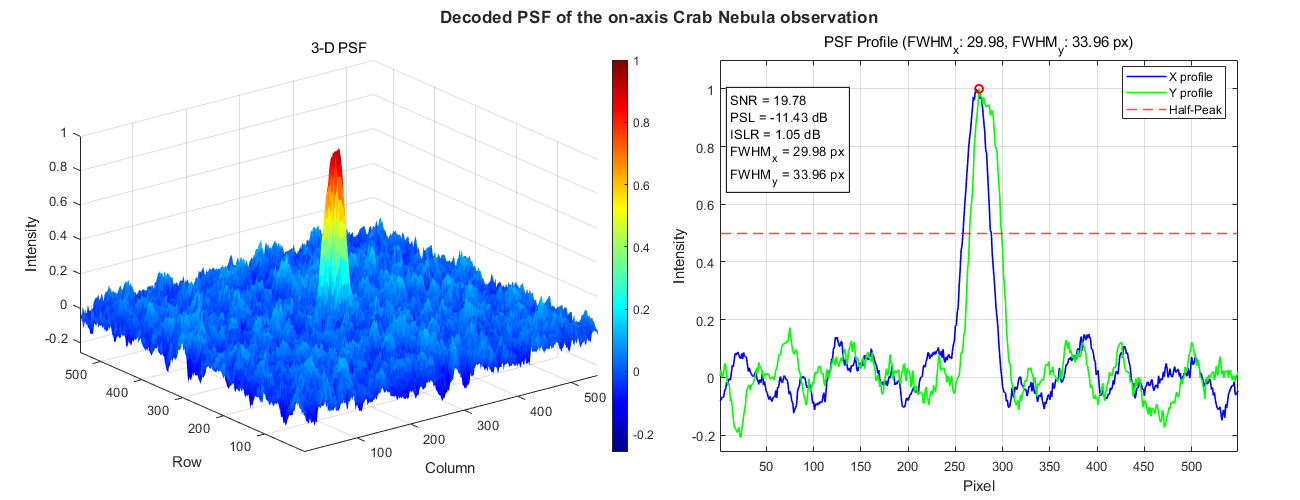}
  \caption{Decoded point-spread function of the simulated on-axis Crab Nebula
           observation (100\,s, Geant4; source plus CXB and proton-induced background),
           obtained with the measured MURA$_2$ aperture. Left: 3-D PSF, with the median
           background subtracted and the peak normalised to unity. Right: X (blue) and Y
           (green) profiles through the peak; the red dashed line marks the half maximum.
           A single peak is recovered, with SNR\,$=19.78$, PSL\,$=-11.43$\,dB,
           ISLR\,$=1.05$\,dB, FWHM$_x=29.98$\,px and FWHM$_y=33.96$\,px.}
  \label{fig:crab_psf}
\end{figure}

The simulated detector-plane count map of the Crab scenario was decoded by cyclic
cross-correlation (Eq.~\ref{eq:fft_decode}) with a balanced ($\pm1$) decoder
constructed at pixel level directly from the measured MURA$_2$ aperture map of
Section~\ref{sec:fabrication}, without any additional calibration step. Because the
$57\times57$ pattern is periodic with $p=29$ (Eq.~\ref{eq:shift}), the detector image
was folded onto a single $29\times29$-cell period before decoding; decoding the whole
extended pattern would instead reproduce the source peak at one-period offsets.
Figure~\ref{fig:crab_psf} shows a single, clean, well-localised point-source peak, with
SNR\,$=19.78$, PSL\,$=-11.43$\,dB, ISLR\,$=1.05$\,dB, FWHM$_x=29.98$\,px and
FWHM$_y=33.96$\,px. Here PSL and ISLR are evaluated using the same $3\times3$-pixel main-lobe
window as defined in Section~\ref{subsec:method_eval}, on a background-subtracted,
peak-normalised reconstruction. The result shows that decoding with the measured aperture map,
obtained without a separate calibration exposure, yields a usable point-source reconstruction
under realistic instrument and background conditions.

\section{Discussion}
\label{sec:discussion}

\subsection{Fabrication-error sensitivity}
\label{subsec:discussion_mura}

The correlation hierarchy can be understood from the material-process chain of lead-glass
microchannel masks, together with the non-local error propagation of MURA decoding described
by Eq.~(\ref{eq:psf_decomp}). Thermal drawing produces fibre-to-fibre diameter variations
(reflected in $CV$) that scale with furnace temperature fluctuations. Hot-press fusion
generates non-uniform inter-fibre stresses that accumulate into the global tilt gradients
visible in Figure~\ref{fig:heatmaps}. Chemical etching removes glass at rates that depend on
local composition and surface condition, producing the irregular edge profiles captured by
circularity $C$ and the wall notches captured by solidity $S$. The observed hierarchy,
tilt $>$ solidity $\approx$ circularity $>$ CV, is therefore not only a ranking of error
amplitudes but also a consequence of how different fabrication errors enter the decoding
spectrum. The tilt angle $\theta$ introduces a systematic phase bias concentrated toward low
spatial frequencies, whereas $C$ and $S$ mainly introduce high-frequency edge noise; because
the MURA cyclic-correlation response is more sensitive to coherent low-frequency errors, tilt
shows the strongest correlation with reconstruction degradation.

This non-local error propagation distinguishes MURA coded apertures from MPO-based
focusing instruments, where a mis-tilted channel displaces only the affected solid angle
rather than the full reconstructed field \cite{Li2021,LeDuigou2017,Cheng2024}. The underlying
fabrication-error mechanisms are nonetheless similar in principle, and we plan to apply the
morphological recognition pipeline developed here to our lobster-eye MPO products in future
work.

\subsection{Implications for process optimisation}
\label{subsec:process}

The correlation ranking translates directly into a prioritised improvement programme.
\textit{Tilt} is the highest-priority target ($r=0.95$, the strongest single predictor):
the root cause is non-uniform temperature during hot-press fusion, which can be addressed by
improving furnace thermal uniformity, introducing a controlled slow-cooling ramp, and
implementing in-situ multi-point temperature monitoring. \textit{Solidity and circularity}
are the second-priority targets ($r=-0.90$ and $r=-0.93$ respectively): both are governed by
the chemical etching step and can be improved by tightening etchant concentration control,
limiting total etch duration to prevent over-etching, and optimising cladding glass
composition for more isotropic dissolution. \textit{Area CV} is the lowest-priority
parameter ($r=0.66$) but is not negligible; closed-loop fibre-diameter feedback during
thermal drawing would provide a secondary improvement, particularly for PSL and SNR.

\subsection{Prospects for astronomical observation with the SXI}
\label{subsec:astro_applications}

Combined with the fabrication and calibration results above, the Geant4 Crab Nebula
reconstruction of Section~\ref{subsec:geant4_validation} shows that decoding directly from the
measured aperture map, without a separate calibration exposure, already yields a usable
point-source reconstruction under realistic instrument and background conditions. This points
to several natural observation modes for compact SXI-type payloads.

The wide fully-coded field of view lets the instrument monitor several hard X-ray sources at
once, which makes it well suited to detecting and localising, at the arcminute level,
serendipitous transients such as gamma-ray bursts, X-ray flashes, fast X-ray transients and
outbursting X-ray binaries without prior pointing knowledge; every source in the field is
sampled in each exposure, not only the one being tracked. The same property supports long,
uninterrupted light curves of persistently variable sources such as accreting neutron stars,
black hole X-ray binaries and AGN. Flown as a small constellation in low-Earth or distant
retrograde orbit, several SXI modules could jointly cover the Galactic Centre region, with its
concentration of type-I X-ray burst sources, SFXTs and persistent binaries, and follow
accretion-state transitions and burst recurrence on timescales that a single narrow-field
pointing cannot reach.

The compact, sub-kilogram SXI module suits both LEO small-satellite platforms and DRO
deployment as a secondary payload on lunar or deep-space missions: LEO favours frequent
ground contact and low per-unit launch cost for constellation operation, while DRO offers a
low-particle-background environment with broad sky coverage free of Earth occultation. In
either orbit the instrument could also be re-pointed toward the Moon during solar
energetic-particle events, imaging the characteristic X-ray fluorescence lines that
bombarding particles excite in the lunar regolith and so contributing spatially resolved
elemental maps that complement gamma-ray spectrometer data.

\section{Conclusions}
\label{sec:conclusions}

We have proposed and validated a quantitative evaluation framework for fabrication errors
in lead-glass MURA coded apertures, and demonstrated its dual utility: as a diagnostic
tool for process optimisation, and as a metrology input for calibration-informed image
reconstruction. The main conclusions are as follows.

\begin{itemize}

  \item A six-stage morphological recognition pipeline extracts four geometric parameters
        (tilt angle $\theta$, area coefficient of variation $CV$, circularity $C$, and
        solidity $S$) from high-resolution microscopy images without manual annotation.
        By applying this pipeline to sixteen shift-equivalent sub-windows per mask, we obtain
        spatially resolved $4\times4$ heatmaps that separate the two fabrication generations
        in a physically meaningful way: MURA$_1$ exhibits tilt angles of 2.45--3.89\arcdeg{} and
        area CV up to 0.096, whereas MURA$_2$ reduces these values to 1.15--1.44\arcdeg{} and
        0.041--0.072 with markedly improved spatial uniformity. These differences are difficult
        to judge by eye, but they are large enough to produce measurable imaging degradation.

  \item The dominant source of PSF degradation is global array tilt ($r = 0.95$ with ISLR),
        which originates in non-uniform hot-press temperature and propagates coherently into
        low-frequency reconstruction sidelobes. Edge-shape regularity, captured jointly by
        circularity ($r = -0.93$) and solidity ($r = -0.90$), ranks second, while
        fibre-area dispersion ($r = 0.66$) is a lesser contributor. Each metric traces to a
        distinct fabrication step: hot-press fusion, chemical etching, and thermal drawing
        respectively.

  \item Rather than requiring a separate calibration measurement, the microscopy-derived
        aperture map feeds directly into a fabrication-aware, Wiener-regularised inverse
        decoder $G_{\mathrm{opt}}$. Across the simulated observation conditions considered
        in this work, $G_{\mathrm{opt}}$ consistently outperforms the standard balanced
        decoder $G_{\mathrm{real}}$ in SNR, PSL and FWHM, with the two decoders converging
        only below $N_{\mathrm{ph}}\lesssim10^{-2}$ photons per open pixel, where Poisson
        statistics become the limiting factor rather than fabrication error.

  \item A full Geant4 Monte Carlo simulation of the SXI instrument, using the measured
        aperture of the latest-generation (MURA$_2$) mask and the same 6U CubeSat mass model,
        orbit and background components as the companion SXI paper, validated the
        fabrication-characterisation approach. A 100\,s simulated Crab Nebula observation
        decoded with the fabrication-matched balanced decoder $G_{\mathrm{real}}$,
        constructed directly from the measured aperture map without any additional
        calibration exposure, recovers a clean, well-localised point-spread function under
        instrument-realistic conditions, confirming that the measured aperture map is a
        reliable substitute for an ideal coding pattern.

\end{itemize}

This work has evaluated the fabrication errors of a novel lead-glass MURA coded aperture,
analysed their impact on imaging quality, and demonstrated its applicability to realistic
astronomical observations. Building on this validation, the next step is to combine improved
hot-press thermal control with laboratory X-ray source imaging tests, so that the
simulation-based performance predictions can be confirmed under measured photon-flux and
background conditions.

\backmatter

\section*{Declarations}

\bmhead{Funding}
This work was supported by the National Natural Science Foundation of China
(NNSFC; grant Nos. 12673120, 42474222, 12173038, and 12573105) and the Strategic Priority
Research Program of the Chinese Academy of Sciences (grant No. XDA15360000, including
No. XDA15360102).

\bmhead{Competing interests}
The authors have no competing interests to declare that are relevant to the content of this
article.

\bmhead{Data availability}
The data supporting the findings of this study are available from the corresponding author
upon reasonable request.

\bmhead{Author contributions}
Xinqiao Li: Conceptualization, Supervision, Project administration. Lu Wang: Data curation,
Formal analysis, Methodology, Software, Visualization, Writing -- original draft. Dali Zhang:
Methodology, Investigation, Discussion, Writing -- review \& editing. Longhui Li, Sheng Yang,
Xiangyang Wen, Ke Gong, Hailing Qin, Chenwei Wang, Zhenghua An, Haopeng Li, Chao Zheng,
Jiacong Liu, Xiaoqing Cong, Shaolin Xiong, Xiaojing Liu, Xiang Ma, Xiaoyun Zhao, Min Gao,
Jinzhou Wang, Zhiqiang Ding, Dejun Gong, and Jiaqi Zheng: Formal analysis, Discussion,
Writing -- review \& editing.

\bibliography{MURA_code_mask_EA}

@article{Ables1968,
  author  = {Ables, J. G.},
  title   = {Fourier transform photography: a new method for {X}-ray astronomy},
  journal = {Proceedings of the Astronomical Society of Australia},
  volume  = {1},
  pages   = {172},
  year    = {1968}
}

@article{Amati2021,
  author  = {Amati, L. and O'Brien, P. T. and G{\"o}tz, D. and Bozzo, E. and Santangelo, A. and Tanvir, N. and Frontera, F. and others},
  title   = {The {THESEUS} space mission: science goals, requirements and mission concept},
  journal = {Experimental Astronomy},
  volume  = {52},
  pages   = {183--218},
  year    = {2021},
  doi     = {10.1007/s10686-021-09807-8}
}

@article{Angel1979,
  author  = {Angel, J. R. P.},
  title   = {Lobster eyes as {X}-ray telescopes},
  journal = {The Astrophysical Journal},
  volume  = {233},
  pages   = {364--373},
  year    = {1979},
  doi     = {10.1086/157208}
}

@article{Barthelmy2005,
  author  = {Barthelmy, S. D. and Barbier, L. M. and Cummings, J. R. and others},
  title   = {The {Burst Alert Telescope} ({BAT}) on the {SWIFT} {Midex} mission},
  journal = {Space Science Reviews},
  volume  = {120},
  pages   = {143--164},
  year    = {2005},
  doi     = {10.1007/s11214-005-5096-3}
}

@article{Bird2016,
  author  = {Bird, A. J. and Bazzano, A. and Malizia, A. and others},
  title   = {The {IBIS} soft gamma-ray sky after 1000 {INTEGRAL} orbits},
  journal = {The Astrophysical Journal Supplement Series},
  volume  = {223},
  pages   = {15},
  year    = {2016},
  doi     = {10.3847/0067-0049/223/1/15}
}

@article{Bouchet2010,
  author  = {Bouchet, L. and Roques, J.-P. and Jourdain, E.},
  title   = {On the morphology of the electron-positron annihilation emission as seen by {SPI/INTEGRAL}},
  journal = {The Astrophysical Journal},
  volume  = {720},
  pages   = {1772--1780},
  year    = {2010},
  doi     = {10.1088/0004-637X/720/2/1772}
}

@article{Bradley2007,
  author  = {Bradley, D. and Roth, G.},
  title   = {Adaptive thresholding using the integral image},
  journal = {Journal of Graphics Tools},
  volume  = {12},
  number  = {2},
  pages   = {13--21},
  year    = {2007}
}

@article{Braga1991,
  author  = {Braga, J. and Villela, T. and Jayanthi, U. B. and D'Amico, F. and Neri, J. A.},
  title   = {A new mask-antimask coded-aperture telescope for hard {X}-ray astronomy},
  journal = {Experimental Astronomy},
  volume  = {2},
  number  = {2},
  pages   = {101--113},
  year    = {1991},
  doi     = {10.1007/BF00576323}
}

@inproceedings{Brown2023,
  author    = {Brown, S. T. and Sobota, R. and Goodman, D. I. and others},
  title     = {Improvement in coded-aperture image quality using continuous mask rotation},
  booktitle = {Proceedings of the INMM \& ESARDA 2023 Joint Annual Meeting},
  year      = {2023}
}

@article{Busboom1998,
  author  = {Busboom, A. and Elders-Boll, H. and Schotten, H. D.},
  title   = {Uniformly redundant arrays},
  journal = {Experimental Astronomy},
  volume  = {8},
  pages   = {97},
  year    = {1998}
}

@article{Cheng2024,
  author  = {Cheng, H. and Ling, Z. and Zhang, C. and others},
  title   = {Ground calibration result of the {Lobster Eye Imager for Astronomy}},
  journal = {Experimental Astronomy},
  volume  = {57},
  pages   = {10},
  year    = {2024},
  doi     = {10.1007/s10686-024-09932-0}
}

@article{Cheng2025,
  author  = {Cheng, H. and Zhang, C. and Ling, Z. and Sun, X. and Sun, S. and Liu, Y. and others},
  title   = {Ground calibration result of the wide-field {X}-ray telescope ({WXT}) onboard the {Einstein Probe}},
  journal = {Experimental Astronomy},
  volume  = {60},
  pages   = {15},
  year    = {2025},
  doi     = {10.1007/s10686-025-10025-9}
}

@inproceedings{Colosimo2023,
  author    = {Colosimo, J. M. and Falcone, A. D. and Wages, M. and others},
  title     = {Current status of the {BlackCAT} {CubeSat}},
  booktitle = {UV, X-Ray, and Gamma-Ray Space Instrumentation for Astronomy XXIII},
  editor    = {Siegmund, O. H. and Hoadley, K.},
  series    = {Proc. SPIE},
  volume    = {12678},
  pages     = {1267811},
  year      = {2023},
  doi       = {10.1117/12.2669308}
}

@article{Cordier2025,
  author  = {Cordier, B. and Wei, J. Y. and Tanvir, N. R. and Vergani, S. D. and others},
  title   = {{SVOM} {GRB} 250314{A} at $z\simeq7.3$: an exploding star in the era of re-ionization},
  journal = {Astronomy and Astrophysics},
  volume  = {704},
  pages   = {{L7}},
  year    = {2025},
  doi     = {10.1051/0004-6361/202556580}
}

@article{Cornelisse2003,
  author  = {Cornelisse, R. and {in 't Zand}, J. J. M. and Verbunt, F. and others},
  title   = {Six years of {BeppoSAX} {Wide Field Cameras} observations of nine galactic type {I} {X}-ray bursters},
  journal = {Astronomy and Astrophysics},
  volume  = {405},
  pages   = {1033--1042},
  year    = {2003},
  doi     = {10.1051/0004-6361:20030629}
}

@article{Costa1997,
  author  = {Costa, E. and Frontera, F. and Heise, J. and others},
  title   = {Discovery of an {X}-ray afterglow associated with the $\gamma$-ray burst of 28 {February} 1997},
  journal = {Nature},
  volume  = {387},
  pages   = {783--785},
  year    = {1997},
  doi     = {10.1038/42885}
}

@article{Dicke1968,
  author  = {Dicke, R. H.},
  title   = {Scatter-hole cameras for {X}-rays and gamma rays},
  journal = {The Astrophysical Journal},
  volume  = {153},
  pages   = {{L101}},
  year    = {1968}
}

@inproceedings{Falcone2024,
  author    = {Falcone, A. D. and Colosimo, J. M. and Wages, M. and others},
  title     = {{BlackCAT}: an upcoming soft {X}-ray coded aperture telescope on a {6U} {CubeSat}},
  booktitle = {Space Telescopes and Instrumentation 2024: Ultraviolet to Gamma Ray},
  series    = {Proc. SPIE},
  volume    = {13093},
  pages     = {1309317},
  year      = {2024},
  doi       = {10.1117/12.3020370}
}

@article{Fenimore1978,
  author  = {Fenimore, E. E. and Cannon, T. M.},
  title   = {Coded aperture imaging with uniformly redundant arrays},
  journal = {Applied Optics},
  volume  = {17},
  pages   = {337--347},
  year    = {1978},
  doi     = {10.1364/AO.17.000337}
}

@article{Feroci2012,
  author  = {Feroci, M. and Stella, L. and {van der Klis}, M. and others},
  title   = {The {Large Observatory for X-ray Timing} ({LOFT})},
  journal = {Experimental Astronomy},
  volume  = {34},
  pages   = {415--444},
  year    = {2012},
  doi     = {10.1007/s10686-011-9237-2}
}

@article{Giacconi1979,
  author  = {Giacconi, R. and Branduardi, G. and Briel, U. and others},
  title   = {The {Einstein} ({HEAO} 2) {X}-ray Observatory},
  journal = {The Astrophysical Journal},
  volume  = {230},
  pages   = {540--550},
  year    = {1979},
  doi     = {10.1086/157110}
}

@article{Goldwurm1995,
  author  = {Goldwurm, A.},
  title   = {Imaging techniques applied to the coded mask {SIGMA} telescope},
  journal = {Experimental Astronomy},
  volume  = {6},
  pages   = {9},
  year    = {1995}
}

@incollection{GoldwurmGros2023,
  author    = {Goldwurm, A. and Gros, A.},
  title     = {Coded mask instruments for gamma-ray astronomy},
  booktitle = {Handbook of X-ray and Gamma-ray Astrophysics},
  editor    = {Bambi, C. and Santangelo, A.},
  publisher = {Springer},
  address   = {Singapore},
  year      = {2023},
  eprint    = {2305.10130},
  doi       = {10.48550/arXiv.2305.10130}
}

@article{Gottesman1989,
  author  = {Gottesman, S. R. and Fenimore, E. E.},
  title   = {New family of binary arrays for coded aperture imaging},
  journal = {Applied Optics},
  volume  = {28},
  pages   = {4344--4352},
  year    = {1989},
  doi     = {10.1364/AO.28.004344}
}

@article{Gotz2023,
  author  = {G{\"o}tz, D. and Boutelier, M. and Burwitz, V. and Chipaux, R. and Cordier, B. and others},
  title   = {The scientific performance of the microchannel {X}-ray telescope on board the {SVOM} mission},
  journal = {Experimental Astronomy},
  volume  = {55},
  pages   = {487--519},
  year    = {2023},
  doi     = {10.1007/s10686-022-09881-6}
}

@article{Grebenev2012,
  author  = {Grebenev, S. A. and Lutovinov, A. A. and Tsygankov, S. S. and Winkler, C.},
  title   = {Hard-{X}-ray emission lines from the decay of $^{44}${Ti} in the remnant of supernova 1987{A}},
  journal = {Nature},
  volume  = {490},
  pages   = {373--375},
  year    = {2012},
  doi     = {10.1038/nature11473}
}

@article{Gros2003,
  author  = {Gros, A. and Goldwurm, A. and Cadolle-Bel, M. and others},
  title   = {The {INTEGRAL} {IBIS/ISGRI} system point spread function and source location accuracy},
  journal = {Astronomy and Astrophysics},
  volume  = {411},
  pages   = {{L179}},
  year    = {2003},
  doi     = {10.1051/0004-6361:20031584}
}

@article{Harrison2013,
  author  = {Harrison, F. A. and Craig, W. W. and Christensen, F. E. and others},
  title   = {The {Nuclear Spectroscopic Telescope Array} ({NuSTAR}) high-energy {X}-ray mission},
  journal = {The Astrophysical Journal},
  volume  = {770},
  pages   = {103},
  year    = {2013},
  doi     = {10.1088/0004-637X/770/2/103}
}

@article{inTZand2026,
  author  = {{in 't Zand}, J. J. M. and Kuiper, L. and Ceraudo, F. and Evangelista, Y. and Hernanz, M. and Patruno, A.},
  title   = {Simulations of a 2 $\times$ {1.5D} coded aperture camera for {X}-ray astronomy},
  journal = {Astronomy and Astrophysics},
  volume  = {709},
  pages   = {{A177}},
  year    = {2026},
  doi     = {10.1051/0004-6361/202659395}
}

@article{Kaissas_MURA,
  author  = {Kaissas, I. and Papadimitropoulos, C. and Potiriadis, C. and Karafasoulis, K. and Loukas, D. and Lambropoulos, C. P.},
  title   = {Imaging of spatially extended hot spots with coded apertures for intra-operative nuclear medicine applications},
  journal = {Journal of Instrumentation},
  volume  = {12},
  pages   = {{C01059}},
  year    = {2017},
  doi     = {10.1088/1748-0221/12/01/C01059}
}

@article{Kingston2020GI,
  author  = {Kingston, A. M. and Fullagar, W. K. and Myers, G. R. and Adams, D. and Pelliccia, D. and Paganin, D. M.},
  title   = {Inherent dose-reduction potential of classical ghost imaging},
  journal = {Physical Review A},
  volume  = {103},
  pages   = {033503},
  year    = {2021},
  doi     = {10.1103/PhysRevA.103.033503}
}

@article{Kretschmer2013,
  author  = {Kretschmer, K. and Diehl, R. and Krause, M. and others},
  title   = {Kinematics of massive star ejecta in the {Milky Way} as traced by $^{26}${Al}},
  journal = {Astronomy and Astrophysics},
  volume  = {559},
  pages   = {{A99}},
  year    = {2013},
  doi     = {10.1051/0004-6361/201322563}
}

@article{Krivonos2022,
  author  = {Krivonos, R. and Sazonov, S. and Kuznetsova, E. and others},
  title   = {{INTEGRAL}/{IBIS} 17-yr hard {X}-ray all-sky survey},
  journal = {Monthly Notices of the Royal Astronomical Society},
  volume  = {510},
  pages   = {4796--4807},
  year    = {2022},
  doi     = {10.1093/mnras/stab3751}
}

@article{LeStum2026,
  author  = {{Le Stum}, S. and Cangemi, F. and Coleiro, A. and Guillot, S. and others},
  title   = {Detection of oscillations in a type {I} {X}-ray burst of 4{U} 0614+091 with {SVOM/ECLAIRs}},
  journal = {The Astrophysical Journal Letters},
  year    = {2026},
  doi     = {10.3847/2041-8213/ae3174}
}

@article{Lebrun2004,
  author  = {Lebrun, F. and Terrier, R. and Bazzano, A. and others},
  title   = {Compact sources as the origin of the soft $\gamma$-ray emission of the {Milky Way}},
  journal = {Nature},
  volume  = {428},
  pages   = {293--296},
  year    = {2004},
  doi     = {10.1038/nature02407}
}

@article{Li2021,
  author  = {Li, L. and Zhang, C. and Jin, G. and others},
  title   = {Study on the optical properties of {Angel} lobster eye {X}-ray flat micro pore optical device},
  journal = {Optics Communications},
  volume  = {483},
  pages   = {126656},
  year    = {2021},
  doi     = {10.1016/j.optcom.2020.126656}
}

@article{Li2022PASP,
  author  = {Li, L. and Zhang, C. and Jin, G. and others},
  title   = {Fabrication and performance of lobster eye {X}-ray micro pore optics with the ultra-high aspect ratio},
  journal = {Publications of the Astronomical Society of the Pacific},
  volume  = {134},
  pages   = {115002},
  year    = {2022},
  doi     = {10.1088/1538-3873/ac932b}
}

@inproceedings{Marcia2010CCA,
  author    = {Marcia, R. F. and Harmany, Z. T. and Willett, R. M.},
  title     = {Compressive coded apertures for high-resolution imaging},
  booktitle = {Optics, Photonics, and Digital Technologies for Multimedia Applications},
  series    = {Proc. SPIE},
  volume    = {7723},
  pages     = {772304},
  year      = {2010}
}

@inproceedings{Negueruela2006,
  author    = {Negueruela, I. and Smith, D. M. and Torrejon, J. M. and Reig, P.},
  title     = {Supergiant fast {X}-ray transients: a new class of high mass {X}-ray binaries unveiled by {INTEGRAL}},
  booktitle = {The X-ray Universe 2005},
  editor    = {Wilson, A.},
  series    = {ESA Special Publication},
  volume    = {604},
  pages     = {165},
  year      = {2006}
}

@book{Serra1982,
  author    = {Serra, J.},
  title     = {Image Analysis and Mathematical Morphology},
  publisher = {Academic Press},
  address   = {London},
  year      = {1982}
}

@article{Siegert2016,
  author  = {Siegert, T. and Diehl, R. and Khachatryan, G. and others},
  title   = {Gamma-ray spectroscopy of positron annihilation in the {Milky Way}},
  journal = {Astronomy and Astrophysics},
  volume  = {586},
  pages   = {{A84}},
  year    = {2016},
  doi     = {10.1051/0004-6361/201527510}
}

@article{Skinner1995,
  author  = {Skinner, G. K.},
  title   = {Coding (and decoding) coded mask telescopes},
  journal = {Experimental Astronomy},
  volume  = {6},
  pages   = {1},
  year    = {1995},
  doi     = {10.1007/BF00419252}
}

@misc{Tamba2024,
  author       = {Tamba, T. and Odaka, H. and Watanabe, T. and Iwata, T. and Kasuga, T. and Tanimoto, A. and Takashima, S. and Ichihashi, M. and Suzuki, H. and Bamba, A.},
  title        = {Imaging reconstruction method on {X}-ray data of {CMOS} polarimeter combined with coded aperture},
  year         = {2024},
  eprint       = {2407.05443},
  archivePrefix= {arXiv},
  doi          = {10.48550/arXiv.2407.05443}
}

@article{Ubertini2003,
  author  = {Ubertini, P. and Lebrun, F. and {Di Cocco}, G. and others},
  title   = {{IBIS}: the imager on-board {INTEGRAL}},
  journal = {Astronomy and Astrophysics},
  volume  = {411},
  pages   = {{L131}},
  year    = {2003},
  doi     = {10.1051/0004-6361:20031531}
}

@article{Verrecchia2007,
  author  = {Verrecchia, F. and {in 't Zand}, J. J. M. and Giommi, P. and others},
  title   = {The {BeppoSAX} {WFC} {X}-ray source catalogue},
  journal = {Astronomy and Astrophysics},
  volume  = {472},
  pages   = {705--713},
  year    = {2007},
  doi     = {10.1051/0004-6361:20067040}
}

@article{G400Wang_2019,
  title   = {Characterization of a {BSI} {sCMOS} for soft {X}-ray imaging spectroscopy},
  author  = {Wang, W. X. and Ling, Z. X. and Zhang, C. and others},
  journal = {Journal of Instrumentation},
  volume  = {14},
  pages   = {{P02025}},
  year    = {2019},
  doi     = {10.1088/1748-0221/14/02/P02025}
}

@inproceedings{Weisskopf2000,
  author    = {Weisskopf, M. C. and Tananbaum, H. D. and {Van Speybroeck}, L. P. and O'Dell, S. L.},
  title     = {{Chandra X-ray Observatory} ({CXO}): overview},
  booktitle = {X-Ray Optics, Instruments, and Missions III},
  series    = {Proc. SPIE},
  volume    = {4012},
  pages     = {2--16},
  year      = {2000},
  doi       = {10.1117/12.391545}
}

@article{Wen2019,
  author  = {Wen, J. and Long, X. and others},
  title   = {{GRID}: a student project to monitor the transient gamma-ray sky in the multi-messenger astronomy era},
  journal = {Experimental Astronomy},
  volume  = {48},
  pages   = {77--95},
  year    = {2019},
  doi     = {10.1007/s10686-019-09636-w}
}

@inproceedings{Yuan2018,
  author    = {Yuan, W. and Zhang, C. and Chen, Y. and Ling, Z.},
  title     = {{Einstein Probe}: a lobster-eye telescope for monitoring the {X}-ray sky},
  booktitle = {Space Telescopes and Instrumentation 2018: Ultraviolet to Gamma Ray},
  series    = {Proc. SPIE},
  volume    = {10699},
  pages     = {1069925},
  year      = {2018},
  doi       = {10.1117/12.2311822}
}

@incollection{Yuan2022EP,
  author    = {Yuan, W. and Zhang, C. and Chen, Y. and Ling, Z.},
  title     = {The {Einstein Probe} mission},
  booktitle = {Handbook of X-ray and Gamma-ray Astrophysics},
  editor    = {Bambi, C. and Santangelo, A.},
  publisher = {Springer},
  address   = {Singapore},
  year      = {2022},
  doi       = {10.1007/978-981-16-4544-0_151-1}
}

@article{Zhang2020,
  author  = {Zhang, S.-N. and Li, T. and Lu, F. and others},
  title   = {Overview to the {Hard X-ray Modulation Telescope} ({Insight-HXMT}) satellite},
  journal = {Science China Physics, Mechanics \& Astronomy},
  volume  = {63},
  pages   = {249502},
  year    = {2020},
  doi     = {10.1007/s11433-019-1432-6}
}

@misc{Zhang2026SXI,
  author       = {Zhang, D. and Zheng, C. and Wang, L. and Li, H. and Zhang, J. and Li, X. and others},
  title        = {Lightweight {Soft X-ray Imager} ({LSXI}) with glass-based coded mask},
  year         = {2026},
  eprint       = {2609.02058},
  archivePrefix= {arXiv},
  doi          = {10.48550/arXiv.2609.02058}
}

@inproceedings{Godet2014,
  author    = {Godet, O. and Nasser, G. and Atteia, J.-L. and Cordier, B. and Mandrou, P. and others},
  title     = {The {X}-/gamma-ray camera {ECLAIRs} for the gamma-ray burst mission {SVOM}},
  booktitle = {Space Telescopes and Instrumentation 2014: Ultraviolet to Gamma Ray},
  series    = {Proc. SPIE},
  volume    = {9144},
  pages     = {{914424}},
  year      = {2014},
  doi       = {10.1117/12.2055507}
}

@inproceedings{LeDuigou2017,
  author    = {{Le Duigou}, J. M. and Mercier, K. and Gonzalez, F. and others},
  title     = {Optical models of {MXT} using {Zemax}},
  booktitle = {International Conference on Space Optics -- ICSO 2016},
  editor    = {Karafolas, N. and Cugny, B. and Sodnik, Z.},
  series    = {Proc. SPIE},
  volume    = {10562},
  pages     = {{105620T}},
  year      = {2017},
  doi       = {10.1117/12.2296139}
}

@inproceedings{G400camera,
  author    = {Wang, W. and Ling, Z. and Zhang, C. and others},
  title     = {Design and test results of scientific {X}-ray {CMOS} cameras},
  booktitle = {X-Ray, Optical, and Infrared Detectors for Astronomy X},
  series    = {Proc. SPIE},
  volume    = {12191},
  pages     = {{121910L}},
  year      = {2022},
  doi       = {10.1117/12.2628842}
}

\end{document}